\documentclass[11pt]{article}
\PassOptionsToPackage{hyperfootnotes=false}{hyperref}
\usepackage[preprint]{acl}
\ifdefined\pdfminorversion\pdfminorversion=7\fi
\usepackage{times}
\usepackage{latexsym}
\usepackage[T1]{fontenc}
\usepackage[utf8]{inputenc}
\usepackage{microtype}
\usepackage{inconsolata}
\usepackage{graphicx}
\graphicspath{{./}}
\usepackage{booktabs}
\usepackage{multirow}
\usepackage{array}
\usepackage{amsmath,amssymb,amsthm}
\usepackage{algorithm}
\usepackage{algorithmic}
\usepackage{placeins}
\hypersetup{
  pdftitle={Dynamic Transformer Block Selection in Proxy Models for Privacy-Preserving Edge\textendash Cloud Collaboration},
  pdfauthor={Kaixuan Sun, Kangkang Sun, Xiuzhen Chen, Jianhua Li, Feng Sang},
  pdfsubject={arXiv preprint}
}

\newcommand{\method}{\mbox{DUPLEX}}
\newcommand{\loss}{\mathcal{L}}

\newtheorem{corollary}{Corollary}
\newtheorem{proposition}{Proposition}

\title{Dynamic Transformer Block Selection in Proxy Models\\
for Privacy-Preserving Edge--Cloud Collaboration}
\author{%
  \normalsize\bfseries
  Kaixuan Sun\textsuperscript{1}\quad
  Kangkang Sun\textsuperscript{1}\quad
  Xiuzhen Chen\textsuperscript{1}\thanks{Corresponding author.}\quad
  Jianhua Li\textsuperscript{1}\quad
  Feng Sang\textsuperscript{2}\\[4pt]
  \normalfont\normalsize\textsuperscript{1}School of Computer Science, Shanghai Jiao Tong University, Shanghai, China\\
  \normalfont\normalsize\textsuperscript{2}School of Computer Science, Northwestern Polytechnical University, Xi'an, China}

\begin{document}
\maketitle

\begin{abstract}
Large language models (LLMs) in the cloud can benefit from
the task-specific knowledge of small language models (SLMs)
on edge devices. However, sharing this knowledge requires
protecting private records and limiting communication.
We propose \method{}, a differentially private framework in
which each client distills knowledge from its SLM into a
lightweight proxy that teaches the cloud LLM
on public inputs. Knowledge transfer therefore depends on how well the proxy
captures local knowledge. Under differential privacy, we find that freezing
some Transformer blocks can improve proxy performance over
updating the entire model. Updating more blocks increases
learning capacity but also exposes more parameters to
privacy noise. Our analysis quantifies this trade-off and
identifies when the additional learning benefits outweigh
the effects of privacy noise. Guided by this analysis, we
propose \emph{Dynamic Transformer Block Selection}, an
algorithm that determines how many blocks to update
at each step under given privacy and communication budgets.
Across three tasks, two cloud models, and two privacy budgets,
\method{}-Half improves mean cloud \mbox{ROUGE-L} by 5.03 points
over FedSVD, the strongest baseline, while reducing total
communication by 92.6\%. Under the same communication budget,
dynamic block selection improves mean cloud \mbox{ROUGE-L} by
1.90 points over \mbox{static selection}.
\end{abstract}

\section{Introduction}

Cloud-hosted large language models (LLMs) have broad language
capabilities, while small language models (SLMs) on edge devices
learn task-specific knowledge from local data. Sharing this
knowledge can improve cloud LLMs on local tasks but requires
protecting individual records and limiting communication.
To protect these records, differentially private stochastic
gradient descent (DP-SGD) adds noise to gradients,
which can degrade performance \citep{abadi2016deep}.
Moreover, federated methods such as FFA-LoRA and FedASK
train compact adapters under differential privacy but require
multiple communication rounds \citep{sun2024ffalora,wen2025fedask}.
DP-OPT shares differentially private prompts at low
communication cost but keeps the cloud model frozen
\citep{hong2024dpopt}.

We propose \method{} (Dynamic Uplink Proxy Learning and Exchange),
a framework for private knowledge sharing between heterogeneous
edge and cloud models.\footnote{Code: \url{https://github.com/Kaslanae/DUPLEX}} Each client privately fine-tunes its SLM and
distills its knowledge into a lightweight proxy that the cloud
uses to train the LLM. The proxy serves as a student at the edge
and a teacher in the cloud, making it a key component of
edge--cloud knowledge sharing.

Under differential privacy, we find that freezing some of the
proxy's Transformer blocks can yield better performance than
updating the entire model. Although updating more blocks
increases learning capacity, the privacy noise introduced into
the additional parameters can outweigh this benefit.
To quantify this trade-off, we establish a relationship between the number of
updated blocks, the privacy budget, and the expected proxy
loss after one AdamW step. On this basis, we propose the
\emph{Dynamic Transformer Block Selection} algorithm. Under given privacy
and communication budgets, the algorithm selects how many blocks to update
at each step to improve proxy utility and, in turn, cloud LLM
performance. Across three tasks, two cloud models, and two
privacy budgets, \mbox{\method{}-Half} improves mean cloud
\mbox{ROUGE-L} by 5.03 points over FedSVD, the strongest
baseline, while reducing total communication by 92.6\%.

Our contributions are listed as follows:
\begin{list}{\labelitemi}{\setlength{\leftmargin}{1em}\setlength{\itemsep}{2pt}\setlength{\parsep}{0pt}}
    \widowpenalty=10000
    \item \textbf{Proxy Distillation Architecture.}
    We propose a framework in which each client distills local
    knowledge into a lightweight proxy under differential privacy,
    and the cloud reconstructs the proxy to train the LLM on public inputs.

    \item \textbf{Dynamic Block Selection Algorithm.}
    Guided by our analysis, the algorithm predicts loss changes
    for different block counts and selects the update with the
    lowest measured loss among the top-\(K\) candidates under
    given privacy and communication budgets.

    \item \textbf{Evaluation.}
    We conduct extensive experiments across a wide range of settings.
    Compared with the strongest baseline, \mbox{\method{}-Half}
    achieves higher mean cloud \mbox{ROUGE-L} with substantially
    less total communication.
\end{list}

\section{Related Work}

\paragraph{Edge--cloud knowledge sharing.}
FedProxy fine-tunes a compressed version of the cloud LLM
across clients \citep{fedproxy2026}. FedDF trains a server
model on unlabeled data using predictions from an ensemble
of client models \citep{lin2020feddf}. DP-OPT generates
private prompts for a frozen cloud model \citep{hong2024dpopt},
while Aug-PE generates differentially private synthetic text
for training \citep{xie2024augpe}. In \method{}, lightweight
proxies learn from local SLMs and then teach the cloud LLM.

\paragraph{Private model adaptation.}
\citet{mireshghallah2022dpcompression} apply DP-SGD to
distillation and pruning. FFA-LoRA, FedASK, and FedSVD use
low-rank adapters for private federated fine-tuning
\citep{sun2024ffalora,wen2025fedask,lee2025fedsvd}.
Projected DP-SGD restricts noisy gradients to a low-dimensional
subspace learned from public data \citep{zhou2021projected}.
\method{} selects how many Transformer blocks to update
at each step under given privacy and communication budgets.

\paragraph{Curvature-aware optimization.}
DP-SAT seeks flat minima, where small changes in model
weights have little effect on the loss \citep{park2023dpsat}.
It reuses the previous noisy gradient to perturb the weights
before computing the next gradient. NoiseCurve estimates
curvature from unlabeled public data to correlate privacy
noise across training steps \citep{curvaturedpsgd2025}.
\method{} uses curvature to predict how updating different
numbers of Transformer blocks would affect proxy loss.

\section{Preliminaries}
\label{sec:preliminaries}

\paragraph{Edge--cloud setting.}
A cloud LLM \(M_\phi\) serves multiple clients with SLMs \(S_k\).
Client \(k\) holds
private pairs \(D_k^{\mathrm{priv}}=\{(x_i^k,y_i^k)\}_i\) and
unlabeled public inputs \(D_k^{\mathrm{pub}}=(x_i^{k,\mathrm{pub}})_i\).
Let \(P_\theta\) denote the proxy. The cloud and client \(k\)
share the same ordered public inputs \(D_k^{\mathrm{pub}}\) and
initial proxy weights \(\theta_0\). We omit the client index
\(k\) when describing operations on a single client.

\paragraph{Differential privacy.}
Fix the public data, pretrained models, and settings.
Neighboring datasets \(D\sim D'\) differ by one added or removed record.
A mechanism \(\mathcal M\) satisfies \((\epsilon,\delta)\)-differential
privacy (DP) if, for all such pairs and measurable events \(E\),
\begin{equation}
 \Pr[\mathcal M(D)\in E]
 \le e^\epsilon \Pr[\mathcal M(D')\in E]+\delta.
 \label{eq:sample_adjacency}
\end{equation}

In \method{}, the privacy budget \((\epsilon,\delta)\) covers
both local SLM fine-tuning and proxy distillation.

\paragraph{Transformer block updates.}
The proxy consists of \(L\) Transformer blocks. At each
distillation step, \method{} selects how many of the last
blocks to update. For \(1\le m<L\), \(A(m)\) indexes the
parameters of the last \(m\) blocks and the final layer
normalization. \(A(L)\) indexes all proxy parameters,
including the embeddings.
The candidates \(\mathcal A=\{A(1),\ldots,A(L)\}\) are nested.
Write \(\theta[V]\) for the weights indexed by \(V\subseteq A(L)\).

At step \(t=1,\ldots,T\), the client updates \(m_t\) proxy
blocks using \(A_t=A(m_t)\). Since \(m_t\) can vary across
steps, the final upload must include every
parameter updated during distillation. Starting from
\(U_0=\varnothing\), the union \(U_t=U_{t-1}\cup A_t\)
tracks the indices of all updated weights.

\begin{figure*}[t]
\centering
\includegraphics[width=\textwidth]
{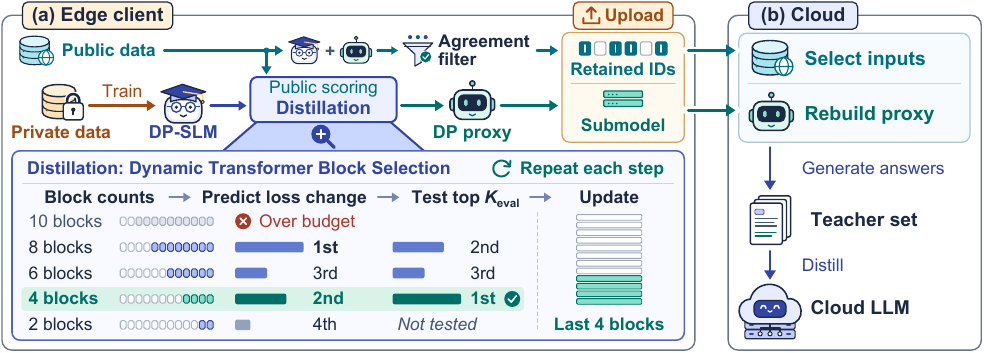}
\caption{Overview of \method{}. (a) The client trains both models on private records and compares updates on public inputs.
In this example, it tests three block counts and updates four blocks.
(b) The cloud reconstructs the proxy to train the LLM on retained inputs.}
\label{fig:duplex_overview}
\end{figure*}

\paragraph{Communication budget.}
Let \(\operatorname{Comm}(V)\) denote the size of the submodel
\(\theta[V]\) in bytes. It is nondecreasing in \(V\), with
\(C_{\mathrm{full}}=\operatorname{Comm}(A(L))\).
For nested candidates, the largest block count used
determines which weights to upload
\begin{equation}
 U_T=A\!\left(\max_{1\le t\le T}m_t\right).
 \label{eq:upload_union}
\end{equation}

For example, updating six, eight, and then six blocks
leaves eight blocks in the upload. The budget
\(B_{\mathrm{comm}}\) applies to the submodel.
Assuming one block fits, the largest allowed count
among \(m=1,\ldots,L\) is
\begin{equation}
 \thickmuskip=3mu minus 2mu
 m_{\max}=\max\{m:\operatorname{Comm}(A(m))\le B_{\mathrm{comm}}\}.
 \label{eq:feasible_candidates}
\end{equation}

Thus \(\operatorname{Comm}(U_T)\le B_{\mathrm{comm}}\) exactly
when \(m_t\le m_{\max}\) at every step. The allowed candidates
form the set \(\mathcal F=\{A(1),\ldots,A(m_{\max})\}\),
with \(R=A(m_{\max})\) as the largest candidate.
Since every update is confined to \(R\),
\({A_t\subseteq U_t\subseteq R}\) at each step.

\section{The \method{} Framework}
\label{sec:method}

As shown in Figure~\ref{fig:duplex_overview}, the proxy
learns from the local SLM on private records and teaches
the cloud LLM on public inputs. Both stages combine
answer cross-entropy \(\loss_{\mathrm{CE}}\) with a smooth L1
loss \(\loss_{\mathrm{hid}}\) that aligns the student's hidden
states with the teacher's. For \(\alpha\in[0,1]\), the loss is
\begin{equation}
 \loss_\alpha=(1-\alpha)\loss_{\mathrm{CE}}
              +\alpha\loss_{\mathrm{hid}}.
 \label{eq:distillation}
\end{equation}

\subsection{Edge-Side Proxy Distillation}

Client \(k\) first fine-tunes \(S_k\) on \(D_k^{\mathrm{priv}}\)
to obtain the teacher \(T_k\). The client then freezes \(T_k\)
and distills its knowledge into the proxy \(P_\theta\) on the same records.
Both stages use AdamW with DP-SGD's per-example
gradient clipping and Gaussian noise.

For each private pair \((x_i^k,y_i^k)\), the proxy learns to
generate \(y_i^k\) and match the hidden states of \(T_k\)
using Eq.~\eqref{eq:distillation} with \(\alpha=\alpha_E\).
At each distillation step, the client uses the
\emph{Dynamic Transformer Block Selection} algorithm
in Section~\ref{sec:analysis} to choose how many blocks to update.

\subsection{Filtering and Upload}

After proxy distillation, the client uses the trained proxy
to generate answers for the public inputs. To limit errors
passed on to the cloud, \method{} filters these answers in
two steps. First, the client rejects empty answers, those that fail
length or repetition checks, and those containing prompt
markers. Let \(r_i^k=1\) if the answer passes these
checks and \(0\) otherwise. The client then measures agreement
with the SLM's answer using BERTScore F1 \(b_i^k\)
\citep{zhang2020bertscore}. Given threshold \(\gamma_k\),
the client retains the indices
\begin{equation}
 \mathcal I_k=\{i:r_i^k=1,\ b_i^k\ge\gamma_k\}.
 \label{eq:teacher_quality}
\end{equation}

The client sends \(U_{k,T}\), the weights \(\theta_{k,T}[U_{k,T}]\),
and the retained indices \(\mathcal I_k\).

\subsection{Cloud Distillation}

The cloud reconstructs each proxy by replacing the entries
of \(\theta_0\) indexed by \(U_{k,T}\) with the uploaded weights.
For each input indexed by \(\mathcal I_k\), the proxy supplies
the answer and hidden states. The cloud trains \(M_\phi\)
by minimizing the mean loss in Eq.~\eqref{eq:distillation}
over all retained pairs with \(\alpha=\alpha_C\).
Appendix~\ref{app:distillation} details both stages.

\section{Dynamic Transformer Block~Selection}
\label{sec:analysis}

\subsection{Motivation for the Algorithm}

As shown in Figure~\ref{fig:theory_validation}(a), updates
with the lowest measured public loss tend to involve fewer
blocks as privacy noise increases. To explain this trend,
we analyze how the block count and privacy budget
affect the expected proxy loss.

Consider one AdamW step \citep{loshchilov2019decoupled}
with fixed weights \(\theta=\theta_{t-1}\), optimizer state,
and private minibatch. The client sets the noise level
based on the privacy budget \(\epsilon\). Let \(Q(\theta)\)
denote the mean distillation loss in Eq.~\eqref{eq:distillation}
over all public inputs paired with answers from the frozen SLM.
Let \(G_t^0(m)\) denote the loss reduction from
updating \(m\) blocks without noise at this step, and
\(P_t(m,\epsilon)\) the expected change in loss due to
noise. The expected loss after the update is
\begin{equation}
 \loss_t(m,\epsilon)=Q(\theta)-G_t^0(m)+P_t(m,\epsilon).
 \label{eq:expected_configuration_score}
\end{equation}

Without noise at step \(t\), the update yields a loss of
\(J_m(0)=Q(\theta)-G_t^0(m)\). Substituting this into
\(P_t(m,\epsilon)=\loss_t(m,\epsilon)-J_m(0)\) gives
Eq.~\eqref{eq:expected_configuration_score}. The expected gain
is \(G_t^0(m)-P_t(m,\epsilon)\).

For \(i<j\), updating \(j\) blocks instead of \(i\)
lowers the expected loss if and only if
\begin{equation}
 G_t^0(j)-G_t^0(i)>P_t(j,\epsilon)-P_t(i,\epsilon).
 \label{eq:block_gain}
\end{equation}

The left side measures the extra gain without noise.
The right side compares the effects of noise on the
two updates. When the right side is larger, updating
fewer blocks yields a lower expected loss. The best count
depends on the weights and AdamW moments, as
Appendix~\ref{app:one_step} shows.

\subsection{Candidate Scoring and Selection}
\label{sec:block_selection}

Equation~\eqref{eq:block_gain} compares expected losses.
At each step, Algorithm~\ref{alg:dynamic_selection} uses the
observed noisy gradient to choose how many blocks
to update. The goal is to minimize the proxy loss
after this step.

\paragraph{Candidate updates.}
The client computes one AdamW direction \(d_t(Z_t)\)
from the noisy private gradient \(Z_t\) on \(R\), using
noise multiplier \(\sigma_P\). For each \(A\in\mathcal F\),
the projection \(\Pi_A\) sets entries outside \(A\) to zero,
giving \(v_{t,A}=\Pi_A d_t(Z_t)\). All candidates share
\(Z_t\), so none requires another private query.

\begin{figure*}[!t]
\centering
\includegraphics[trim=0 3.5bp 0 0bp,clip,width=.96\textwidth]{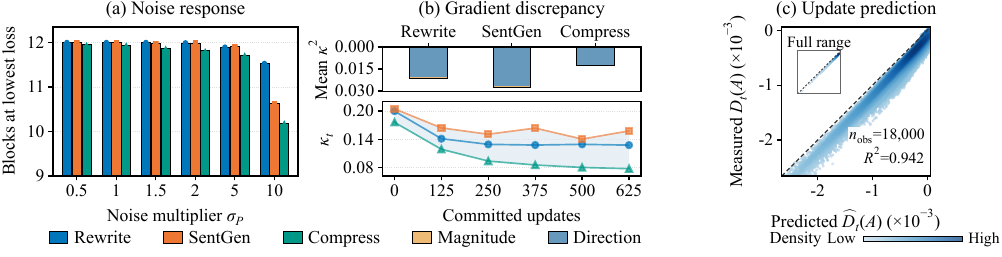}
\caption{Block selection with AdamW and a 120M GPT-2 proxy on Rewrite, SentGen, and Compress.
These tests use reference answers. (a)~Mean block count at the lowest loss per step.
(b)~Magnitude and direction contributions to mean \(\kappa_t^2\) (top) and \(\kappa_t\) over training (bottom).
(c)~Predicted and measured public loss changes for 12 candidates.}
\label{fig:theory_validation}
\end{figure*}

\paragraph{Predicting the loss change.}
The client uses public inputs to compare updates without
accessing private records again. For a fixed candidate \(A\),
let \(\kappa_t\) denote the norm of the difference between
the public and private loss gradients on \(A\).
At learning rate \(\eta\), Cauchy--Schwarz bounds the
gap between the first-order loss changes by
\(\eta\kappa_t\|v_{t,A}\|\).
Figure~\ref{fig:theory_validation}(b) shows that the
public--private gradient gap \(\kappa_t\) on \(A(6)\) narrows
during training on all three tasks. The gradients differ
mainly in direction rather than magnitude. The narrowing
gap supports using public gradients to compare candidate
updates during private training.

All candidates share a public minibatch sampled
uniformly and independently of \(Z_t\). Let \(Q_t\) be
the loss averaged over this batch and
\(D_t(A)=Q_t(\theta-\eta v_{t,A})-Q_t(\theta)\).
For fixed \(m\) and \(Z_t\), averaging \(D_t(A(m))\) over
batches gives the change in \(Q\). Averaging over the
noise then gives \(\mathbb E D_t(A(m))=P_t(m,\epsilon)-G_t^0(m)\)
by Eq.~\eqref{eq:expected_configuration_score}. Appendix~\ref{app:score}
explains why this identity requires a fixed candidate.

\begin{algorithm}[!t]
\captionsetup{font=10pt}
\caption{Dynamic Transformer Block Selection}
\label{alg:dynamic_selection}
\fontsize{10pt}{12pt}\selectfont
\algsetup{linenosize=\relax,indent=1em}
\setlength{\parskip}{0pt}
\raggedright
\textbf{Input}: \(\theta_0,T_k,D_k^{\mathrm{priv}},D_k^{\mathrm{pub}},\mathcal A,T,\eta,B_{\mathrm{comm}}\), DP schedule,
AdamW settings and evaluation limit \(K_{\mathrm{eval}}\)\par
\begin{algorithmic}[1]
\STATE Find \(m_{\max}\) by Eq.~\eqref{eq:feasible_candidates}; form \(\mathcal F\) and \(R\).
\STATE \(K\leftarrow\min(K_{\mathrm{eval}},|\mathcal F|)\), \(U_0\leftarrow\varnothing\).
\STATE Set AdamW moments and step counts to zero.
\FOR{\(t=1,\ldots,T\)}
 \STATE Sample a public batch with targets from \(T_k\).
 \STATE Compute one noisy private gradient \(Z_t\) on \(R\).
 \STATE Form AdamW directions \(v_{t,A}=\Pi_A d_t(Z_t)\).
 \STATE Predict \(\widehat D_t(A)\) for all \(A\in\mathcal F\) by Eq.~\eqref{eq:realized_hessian_score}.
 \STATE Keep the \(K\) candidates with lowest \(\widehat D_t\) in \(\mathcal C_t\).
 \STATE Measure \(D_t(A)\) on the same batch for \(A\in\mathcal C_t\).
 \STATE Restore \(\theta_{t-1}\) after each trial.
 \STATE Choose \(A_t\in\arg\min_{A\in\mathcal C_t}D_t(A)\).
 \STATE \(\theta_t\leftarrow\theta_{t-1}-\eta v_{t,A_t}\), \(U_t\leftarrow U_{t-1}\cup A_t\).
 \STATE Update the AdamW state only on \(A_t\).
\ENDFOR
\STATE \textbf{return} \(U_T,\theta_T[U_T]\).
\end{algorithmic}
\end{algorithm}

Testing every update is expensive. Let \(\tilde g_t\)
and \(\tilde H_t\) be the gradient and Hessian of \(Q_t\)
at \(\theta\). The client predicts \(D_t(A)\) as
\begin{equation}
 \widehat D_t(A)=-\eta\tilde g_t^\top v_{t,A}
 +\tfrac{\eta^2}{2}v_{t,A}^\top\tilde H_t v_{t,A}.
 \label{eq:realized_hessian_score}
\end{equation}

To derive Eq.~\eqref{eq:realized_hessian_score}, fix
\(v=v_{t,A}\) and let \(f(s)=Q_t(\theta-sv)\).
The chain rule gives \(f'(0)=-\tilde g_t^\top v\) and
\(f''(0)=v^\top\tilde H_t v\). The second-order Taylor
expansion of \(f(\eta)-f(0)\) gives the two terms above.
In the first term, a larger \(\tilde g_t^\top v\) predicts a
larger drop in loss. The second accounts for curvature
along \(v\) using a Hessian--vector product.
Figure~\ref{fig:theory_validation}(c) shows that the
predicted loss changes closely follow the measured changes.
This agreement supports using Eq.~\eqref{eq:realized_hessian_score}
to compare candidate updates.

\paragraph{Top-\(K\) selection.}
Small errors, such as those due to finite numerical
precision or the Taylor approximation, can reverse
the ranking of candidates with similar predicted losses.
The client therefore shortlists the \(K\) candidates with
the lowest predicted changes and selects the one with
the lowest measured loss on the same public minibatch.
Let \(\widehat A\) be the candidate with the lowest predicted
change and \(e_t\) the
largest absolute prediction error. For \(K<|\mathcal F|\),
let \(s_t\) be the gap in predicted loss changes between
ranks \(1\) and \(K+1\). In the worst case, the
prediction underestimates \(D_t(\widehat A)\) by \(e_t\)
and overestimates \(D_t(A)\) by \(e_t\) for an excluded
candidate \(A\). Thus, \(D_t(A)-D_t(\widehat A)\ge s_t-2e_t\)
for every excluded candidate. If \(s_t\ge 2e_t\), the
shortlist attains the batch minimum over \(\mathcal F\).
Appendix~\ref{app:shortlist} bounds the loss on all public inputs.

\subsection{Privacy Guarantee}
\label{sec:privacy}

\begin{samepage}
\begin{proposition}[Privacy guarantee]
\label{prop:privacy}
With disjoint client datasets and the calibrated schedule,
\method{} provides record-level \((\epsilon,\delta)\)-DP
for the information released to the cloud.
\end{proposition}
\begin{proof}
The communication budget fixes \(R\) in advance.
All candidates share one sampled Gaussian query \(Z_t\)
per step \citep{mironov2019sampledgaussian}.
For client \(k\), adaptive composition of SLM and proxy
training gives \((\epsilon_k,\delta)\)-DP \citep{mironov2017renyi}.
Selection, filtering, and cloud training use only protected
outputs and public data. Post-processing and parallel
composition give \(\max_k\epsilon_k\le\epsilon\) at fixed
\(\delta\), as detailed in Appendix~\ref{app:slm_accounting}.
\end{proof}
\end{samepage}

\begin{table*}[!t]
\centering
\begingroup
\small
\medmuskip=0mu
\setlength{\tabcolsep}{1.55pt}
\resizebox{\textwidth}{!}{\begin{tabular}{@{}cll*{6}{c}@{}}
\toprule
\multirow{2}{*}{\shortstack{\textbf{Privacy}\\\textbf{budget}}}
& \multicolumn{1}{c}{\multirow{2}{*}{\shortstack{\textbf{Cloud}\\\textbf{model}}}}
& \multirow{2}{*}{\textbf{Method}} & \multicolumn{2}{c}{\textbf{Rewrite}}
& \multicolumn{2}{c}{\textbf{SentGen}} & \multicolumn{2}{c}{\textbf{Compress}}\\
\cmidrule(lr){4-5}\cmidrule(lr){6-7}\cmidrule(lr){8-9}
& & & \textbf{R-1} & \textbf{R-L} & \textbf{R-1} & \textbf{R-L}
& \textbf{R-1} & \textbf{R-L}\\
\midrule
\multirow{16}{*}[-5pt]{\shortstack{\(\epsilon_H\)\\[1pt]\(4.84\)}}
& \multirow{8}{*}{GPT-J-6B} & Zero-shot (w/o fine-tuning) & \(46.39\pm0.00\) & \(39.91\pm0.00\) & \(29.60\pm0.00\) & \(28.58\pm0.00\) & \(53.07\pm0.00\) & \(51.55\pm0.00\)\\
&  & FFA-LoRA~\citep{sun2024ffalora} & \(48.93\pm0.04\) & \(42.49\pm0.06\) & \(46.78\pm0.07\) & \(45.75\pm0.05\) & \(63.92\pm0.02\) & \(62.31\pm0.03\)\\
&  & FedASK~\citep{wen2025fedask} & \(45.88\pm0.02\) & \(39.53\pm0.06\) & \(35.08\pm0.02\) & \(34.06\pm0.01\) & \(55.21\pm0.01\) & \(53.86\pm0.06\)\\
&  & FedSVD~\citep{lee2025fedsvd} & \(67.01\pm0.03\) & \(59.37\pm0.07\) & \(47.81\pm0.06\) & \(46.74\pm0.02\) & \(\boldsymbol{71.48\pm0.02}\) & \(\boldsymbol{69.77\pm0.03}\)\\
&  & DP-OPT~\citep{hong2024dpopt} & \(48.43\pm0.09\) & \(41.63\pm0.07\) & \(31.02\pm0.09\) & \(29.80\pm0.10\) & \(58.00\pm0.05\) & \(56.52\pm0.05\)\\
&  & Aug-PE~\citep{xie2024augpe} & \(58.39\pm0.10\) & \(45.90\pm0.24\) & \(31.02\pm0.06\) & \(29.20\pm0.09\) & \(55.55\pm0.08\) & \(51.25\pm0.14\)\\
\cmidrule(lr){3-9}
&  & \method{}-Half (ours) & \(\underline{75.40\pm0.12}\) & \(\underline{69.24\pm0.07}\) & \(\boldsymbol{50.56\pm0.11}\) & \(\boldsymbol{49.39\pm0.11}\) & \(\underline{70.34\pm0.08}\) & \(\underline{68.26\pm0.03}\)\\
&  & \method{}-Full (ours) & \(\boldsymbol{75.74\pm0.02}\) & \(\boldsymbol{70.17\pm0.07}\) & \(\underline{48.59\pm0.04}\) & \(\underline{47.44\pm0.02}\) & \(70.29\pm0.05\) & \(68.25\pm0.09\)\\
\cmidrule(l){2-9}
& \multirow{8}{*}{\shortstack[l]{Mistral-7B\\v0.3}} & Zero-shot (w/o fine-tuning) & \(48.12\pm0.00\) & \(39.62\pm0.00\) & \(41.62\pm0.00\) & \(40.28\pm0.00\) & \(59.71\pm0.00\) & \(58.04\pm0.00\)\\
&  & FFA-LoRA~\citep{sun2024ffalora} & \(53.95\pm0.02\) & \(52.62\pm0.02\) & \(46.10\pm0.06\) & \(45.09\pm0.03\) & \(65.22\pm0.02\) & \(63.53\pm0.01\)\\
&  & FedASK~\citep{wen2025fedask} & \(51.22\pm0.06\) & \(47.93\pm0.03\) & \(45.73\pm0.03\) & \(44.64\pm0.02\) & \(62.59\pm0.01\) & \(60.90\pm0.02\)\\
&  & FedSVD~\citep{lee2025fedsvd} & \(64.48\pm0.01\) & \(63.23\pm0.02\) & \(45.62\pm0.01\) & \(44.56\pm0.05\) & \(65.58\pm0.01\) & \(63.82\pm0.02\)\\
&  & DP-OPT~\citep{hong2024dpopt} & \(47.81\pm0.06\) & \(39.11\pm0.04\) & \(41.44\pm0.02\) & \(40.19\pm0.05\) & \(57.66\pm0.01\) & \(56.28\pm0.02\)\\
&  & Aug-PE~\citep{xie2024augpe} & \(62.17\pm0.08\) & \(53.90\pm0.12\) & \(28.17\pm0.03\) & \(26.23\pm0.05\) & \(55.23\pm0.07\) & \(50.63\pm0.04\)\\
\cmidrule(lr){3-9}
&  & \method{}-Half (ours) & \(\underline{76.04\pm0.11}\) & \(\boldsymbol{70.75\pm0.06}\) & \(\boldsymbol{50.65\pm0.04}\) & \(\boldsymbol{49.49\pm0.02}\) & \(\boldsymbol{71.11\pm0.05}\) & \(\boldsymbol{69.05\pm0.02}\)\\
&  & \method{}-Full (ours) & \(\boldsymbol{76.06\pm0.03}\) & \(\underline{70.61\pm0.01}\) & \(\underline{49.13\pm0.04}\) & \(\underline{48.00\pm0.01}\) & \(\underline{71.04\pm0.01}\) & \(\underline{69.03\pm0.02}\)\\
\midrule
\multirow{16}{*}[-5pt]{\shortstack{\(\epsilon_L\)\\[1pt]\(2.80\)}}
& \multirow{8}{*}{GPT-J-6B} & Zero-shot (w/o fine-tuning) & \(46.39\pm0.00\) & \(39.91\pm0.00\) & \(29.60\pm0.00\) & \(28.58\pm0.00\) & \(53.07\pm0.00\) & \(51.55\pm0.00\)\\
&  & FFA-LoRA~\citep{sun2024ffalora} & \(47.45\pm0.05\) & \(40.97\pm0.04\) & \(46.04\pm0.01\) & \(44.99\pm0.01\) & \(61.80\pm0.03\) & \(60.23\pm0.02\)\\
&  & FedASK~\citep{wen2025fedask} & \(46.10\pm0.01\) & \(39.77\pm0.02\) & \(33.67\pm0.02\) & \(32.69\pm0.02\) & \(54.83\pm0.03\) & \(53.44\pm0.03\)\\
&  & FedSVD~\citep{lee2025fedsvd} & \(56.52\pm0.03\) & \(49.52\pm0.03\) & \(47.32\pm0.02\) & \(46.26\pm0.01\) & \(69.74\pm0.01\) & \(\underline{68.06\pm0.02}\)\\
&  & DP-OPT~\citep{hong2024dpopt} & \(48.99\pm0.02\) & \(42.23\pm0.04\) & \(29.86\pm0.04\) & \(28.63\pm0.03\) & \(58.00\pm0.01\) & \(56.52\pm0.03\)\\
&  & Aug-PE~\citep{xie2024augpe} & \(60.04\pm0.08\) & \(49.09\pm0.12\) & \(32.08\pm0.04\) & \(30.22\pm0.01\) & \(51.80\pm0.09\) & \(47.40\pm0.05\)\\
\cmidrule(lr){3-9}
&  & \method{}-Half (ours) & \(\underline{75.07\pm0.22}\) & \(\underline{66.81\pm0.20}\) & \(\boldsymbol{49.94\pm0.34}\) & \(\boldsymbol{48.75\pm0.38}\) & \(\underline{69.85\pm0.10}\) & \(67.82\pm0.07\)\\
&  & \method{}-Full (ours) & \(\boldsymbol{75.56\pm0.07}\) & \(\boldsymbol{67.75\pm0.28}\) & \(\underline{47.57\pm0.27}\) & \(\underline{46.35\pm0.26}\) & \(\boldsymbol{70.96\pm0.22}\) & \(\boldsymbol{68.96\pm0.19}\)\\
\cmidrule(l){2-9}
& \multirow{8}{*}{\shortstack[l]{Mistral-7B\\v0.3}} & Zero-shot (w/o fine-tuning) & \(48.12\pm0.00\) & \(39.62\pm0.00\) & \(41.62\pm0.00\) & \(40.28\pm0.00\) & \(59.71\pm0.00\) & \(58.04\pm0.00\)\\
&  & FFA-LoRA~\citep{sun2024ffalora} & \(54.93\pm0.04\) & \(53.50\pm0.07\) & \(45.86\pm0.02\) & \(44.83\pm0.01\) & \(67.03\pm0.02\) & \(65.20\pm0.02\)\\
&  & FedASK~\citep{wen2025fedask} & \(50.92\pm0.03\) & \(46.77\pm0.04\) & \(45.80\pm0.02\) & \(44.65\pm0.02\) & \(62.26\pm0.01\) & \(60.55\pm0.06\)\\
&  & FedSVD~\citep{lee2025fedsvd} & \(62.82\pm0.02\) & \(61.40\pm0.01\) & \(45.91\pm0.01\) & \(44.92\pm0.01\) & \(68.07\pm0.02\) & \(66.21\pm0.03\)\\
&  & DP-OPT~\citep{hong2024dpopt} & \(48.64\pm0.07\) & \(39.64\pm0.05\) & \(41.67\pm0.02\) & \(40.26\pm0.03\) & \(57.66\pm0.04\) & \(56.28\pm0.01\)\\
&  & Aug-PE~\citep{xie2024augpe} & \(61.70\pm0.11\) & \(54.02\pm0.17\) & \(28.70\pm0.02\) & \(26.82\pm0.06\) & \(53.59\pm0.03\) & \(48.99\pm0.04\)\\
\cmidrule(lr){3-9}
&  & \method{}-Half (ours) & \(\underline{74.99\pm0.11}\) & \(\underline{66.78\pm0.13}\) & \(\boldsymbol{50.39\pm0.09}\) & \(\boldsymbol{49.19\pm0.10}\) & \(\underline{70.63\pm0.18}\) & \(\underline{68.63\pm0.22}\)\\
&  & \method{}-Full (ours) & \(\boldsymbol{75.56\pm0.17}\) & \(\boldsymbol{67.73\pm0.08}\) & \(\underline{47.98\pm0.26}\) & \(\underline{46.85\pm0.31}\) & \(\boldsymbol{70.84\pm0.12}\) & \(\boldsymbol{68.82\pm0.08}\)\\
\bottomrule
\end{tabular}}
\endgroup

\caption{Cloud utility under two privacy budgets for GPT-J-6B
and Mistral-7B-v0.3. R-1 and R-L are reported in ROUGE points (0--100).
Results are mean\(\pm\)standard deviation across repeated runs.
Bold and underlined entries indicate the best and second-best scores
for each metric within each cloud model and privacy budget.}
\label{tab:main}
\end{table*}

\section{Experiments}
\label{sec:experiments}

\subsection{Experimental Setup}
\label{sec:experimental_setup}

\paragraph{Dataset.}
The three tasks, Rewrite, SentGen, and Compress, come from
Super-NaturalInstructions \citep{wang2022supernaturalinstructions}.
Each task has 2,000 private training pairs, 2,400 public
inputs, and 400 test pairs, with no overlap.

\paragraph{Models and training.}
We evaluate all methods with GPT-J-6B and Mistral-7B-v0.3 in the cloud.
The edge models are Sheared-LLaMA-1.3B, BLOOM-1.1B, and
Qwen2.5-1.5B-Instruct for Rewrite, SentGen, and Compress, respectively.
The two privacy budgets are \(\epsilon_H=4.84\) and
\(\epsilon_L=2.80\).
\method{} adapts each SLM for 20 epochs and trains
the proxy and cloud LLM for 10 epochs each with AdamW.
By default, the client trains a 120M GPT-2 proxy on a
Jetson Orin NX 16\,GB device, and \method{} sets
\(\alpha_E=\alpha_C=0.5\).

\paragraph{Block counts.}
\method{}-Half and \method{}-Full set \(B_{\mathrm{comm}}\)
to \(0.5C_{\mathrm{full}}\) and \(C_{\mathrm{full}}\), respectively.
For the 120M proxy, Half allows up to eight blocks
and Full allows all 12. The largest candidate under
Half, \(A(8)\), contains 45.57\% of the parameters.
Both settings use \(K_{\mathrm{eval}}=3\).

\paragraph{Baselines.}
\textbf{Cloud Zero-shot} uses the pretrained LLM without adaptation.
\textbf{FFA-LoRA}~\citep{sun2024ffalora} fixes one LoRA factor and
trains the other under DP. \textbf{FedASK}~\citep{wen2025fedask}
uses two-stage sketching to adapt both factors.
\textbf{FedSVD}~\citep{lee2025fedsvd} updates the LoRA basis
by singular value decomposition after aggregation.
All three federated methods run 150 rounds of 25 local updates per client.
\textbf{DP-OPT}~\citep{hong2024dpopt} selects prompts
under DP at the edge for a frozen cloud LLM.
\textbf{Aug-PE}~\citep{xie2024augpe} uses noisy votes to select
synthetic examples for cloud fine-tuning.

\paragraph{Metrics.}
By default, we report scores in points
for \mbox{ROUGE-1} (R-1) and \mbox{ROUGE-L} (R-L).

\subsection{Main Results}
\label{sec:main_results}

As Table~\ref{tab:main} shows, \method{} outperforms all
baselines in mean \mbox{R-L} on both cloud models at each
privacy budget. \method{}-Half leads FedSVD, the strongest
baseline, by 5.03 points on average. The gain is largest
on Rewrite, averaging 10.02 points.
\method{} achieves the highest \mbox{R-L} in every setting except
Compress on \mbox{GPT-J-6B} at \(\epsilon_H\), where FedSVD ranks first.

Tightening the privacy budget reduces mean \mbox{R-L} by
1.37 points for \method{}-Half and 1.17 for \method{}-Full.
Among all baselines, only FedSVD shows a larger drop,
at 1.85 points. In \method{}, stronger privacy noise can
make the proxy's answers less accurate, thereby weakening
the supervision they provide to the cloud model. In contrast,
FFA-LoRA and FedASK aggregate adapter updates, while
DP-OPT and Aug-PE share prompts and synthetic examples,
respectively. However, all four baselines with smaller drops
have lower mean \mbox{R-L} than \method{} at both budgets.

Moreover, we test whether a GPT-2 proxy can teach a
cloud model outside the GPT family by comparing
\mbox{GPT-J-6B} with Mistral-7B-v0.3. With both models
learning from the same GPT-2 proxy, Mistral's mean
\mbox{R-L} exceeds GPT-J's under Half and Full at each
privacy budget, by 0.78\% on average.
This transfer is possible because the cloud learns from
the proxy's answers and hidden states on public inputs
without directly combining the two models' weights.
Hence, the two architectures need not match. These results
suggest that \method{} can transfer knowledge across
heterogeneous models.

\begin{figure}[!t]
\centering
\includegraphics[width=\columnwidth]{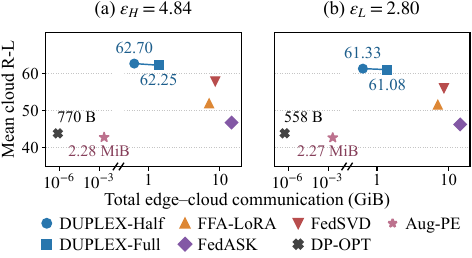}
\caption{Mean cloud R-L and total edge--cloud communication.
Panels show (a) \(\epsilon_H\) and (b) \(\epsilon_L\).
The horizontal axis uses a broken logarithmic scale.}
\label{fig:privacy_comm_utility}
\end{figure}

\begin{table*}[!t]
\centering
\begingroup
\small
\setlength{\tabcolsep}{2pt}
\begin{tabular*}{\textwidth}{@{\extracolsep{\fill}}ccl*{9}{r}@{}}
\toprule
\multirow{2}{*}{\(\epsilon\)} & \multirow{2}{*}{\shortstack{\textbf{Communication}\\\textbf{budget}}} &
\multirow{2}{*}{\textbf{Task}} &
\multicolumn{3}{c}{\textbf{GPT2-120M}} &
\multicolumn{3}{c}{\textbf{GPT-J-6B}} &
\multicolumn{3}{c}{\textbf{Mistral-7B-v0.3}}\\
\cmidrule(lr){4-6}\cmidrule(lr){7-9}\cmidrule(l){10-12}
& & & Static & \method{} & \(\Delta\) & Static & \method{} & \(\Delta\) & Static & \method{} & \(\Delta\)\\
\midrule
\multirow{8}{*}[-2pt]{4.84} & \multirow{4}{*}{Half} & Rewrite & 62.09 & 69.85 & \(+7.76\) & 64.77 & 69.24 & \(+4.47\) & 64.67 & 70.75 & \(+6.08\)\\
 &  & SentGen & 44.83 & 48.98 & \(+4.15\) & 48.73 & 49.39 & \(+0.66\) & 48.45 & 49.49 & \(+1.04\)\\
 &  & Compress & 63.78 & 64.00 & \(+0.22\) & 67.83 & 68.26 & \(+0.43\) & 68.13 & 69.05 & \(+0.92\)\\
 &  & \textbf{Mean} & \textbf{56.90} & \textbf{60.94} & \(\boldsymbol{+4.04}\) & \textbf{60.44} & \textbf{62.30} & \(\boldsymbol{+1.86}\) & \textbf{60.42} & \textbf{63.10} & \(\boldsymbol{+2.68}\)\\
\cmidrule(l){2-12}
 & \multirow{4}{*}{Full} & Rewrite & 71.03 & 70.17 & \(-0.86\) & 66.11 & 70.17 & \(+4.06\) & 65.16 & 70.61 & \(+5.45\)\\
 &  & SentGen & 44.15 & 45.79 & \(+1.64\) & 47.08 & 47.44 & \(+0.36\) & 48.19 & 48.00 & \(-0.19\)\\
 &  & Compress & 64.32 & 65.50 & \(+1.18\) & 67.67 & 68.25 & \(+0.58\) & 68.52 & 69.03 & \(+0.51\)\\
 &  & \textbf{Mean} & \textbf{59.83} & \textbf{60.49} & \(\boldsymbol{+0.66}\) & \textbf{60.28} & \textbf{61.95} & \(\boldsymbol{+1.67}\) & \textbf{60.62} & \textbf{62.55} & \(\boldsymbol{+1.93}\)\\
\midrule
\multirow{8}{*}[-2pt]{2.80} & \multirow{4}{*}{Half} & Rewrite & 60.75 & 66.97 & \(+6.22\) & 63.22 & 66.81 & \(+3.59\) & 63.53 & 66.78 & \(+3.25\)\\
 &  & SentGen & 43.77 & 47.35 & \(+3.58\) & 47.77 & 48.75 & \(+0.98\) & 47.64 & 49.19 & \(+1.55\)\\
 &  & Compress & 63.20 & 63.15 & \(-0.05\) & 67.78 & 67.82 & \(+0.04\) & 68.89 & 68.63 & \(-0.26\)\\
 &  & \textbf{Mean} & \textbf{55.91} & \textbf{59.16} & \(\boldsymbol{+3.25}\) & \textbf{59.59} & \textbf{61.13} & \(\boldsymbol{+1.54}\) & \textbf{60.02} & \textbf{61.53} & \(\boldsymbol{+1.51}\)\\
\cmidrule(l){2-12}
 & \multirow{4}{*}{Full} & Rewrite & 62.06 & 66.52 & \(+4.46\) & 65.17 & 67.75 & \(+2.58\) & 64.72 & 67.73 & \(+3.01\)\\
 &  & SentGen & 42.77 & 45.57 & \(+2.80\) & 46.50 & 46.35 & \(-0.15\) & 47.91 & 46.85 & \(-1.06\)\\
 &  & Compress & 64.53 & 64.66 & \(+0.13\) & 68.02 & 68.96 & \(+0.94\) & 67.77 & 68.82 & \(+1.05\)\\
 &  & \textbf{Mean} & \textbf{56.45} & \textbf{58.92} & \(\boldsymbol{+2.47}\) & \textbf{59.90} & \textbf{61.02} & \(\boldsymbol{+1.12}\) & \textbf{60.14} & \textbf{61.13} & \(\boldsymbol{+0.99}\)\\
\bottomrule
\end{tabular*}
\endgroup
\caption{Proxy R-L and cloud R-L with dynamic and static block selection.
Static updates
\(A(8)\) under Half and \(A(12)\) under Full at every step.
\(\Delta\) is the R-L score of \method{} minus that of Static.
Bold rows show the mean across the three tasks.}
\label{tab:block_selection}
\end{table*}

\begin{figure*}[!t]
\centering
\includegraphics[width=\textwidth]{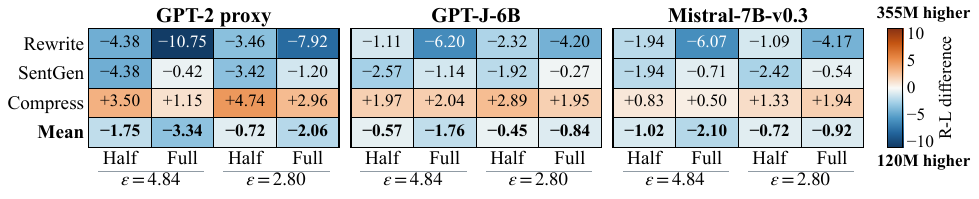}
\caption{Effect of GPT-2 proxy size on R-L. Each cell shows the 355M score minus the 120M score at the same
privacy budget and upload fraction. The last row compares the three-task means.}
\label{fig:proxy_size_delta}
\end{figure*}

\subsection{Further Analysis}
\label{sec:tradeoff_experiment}

\paragraph{Communication and utility.}
Figure~\ref{fig:privacy_comm_utility} shows that \method{}-Half
achieves the highest mean R-L at both privacy budgets
and exchanges the least data among the model-sharing
methods. \mbox{Averaged} across cloud models and privacy budgets,
\method{}-Half reduces total communication by 92.6\%
relative to FedSVD and by 54.4\% relative to \method{}-Full.
In \method{}, the communication budget limits how many blocks
a client can send, while dynamic selection lets the
client choose how many to update at each step.
DP-OPT and Aug-PE exchange less data than \method{}
by sharing prompts and synthetic examples, respectively.
Uploading a proxy requires more communication, but
learning from its answers on public inputs can improve
the cloud LLM's task performance.

\begin{figure*}[!t]
\centering
\begin{minipage}[t]{\columnwidth}
\centering
\vspace{0pt}
\includegraphics[width=\linewidth]{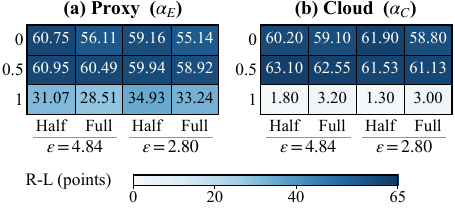}
\caption{Mean test R-L across tasks for (a) the proxy as \(\alpha_E\)
varies and (b) Mistral-7B-v0.3 as \(\alpha_C\) varies with
\(\alpha_E=0.5\). Half and Full denote \method{}-Half and
\method{}-Full, respectively.}
\label{fig:kd_ablation}
\end{minipage}\hfill
\begin{minipage}[t]{\columnwidth}
\centering
\vspace{0pt}
\includegraphics[width=\linewidth]{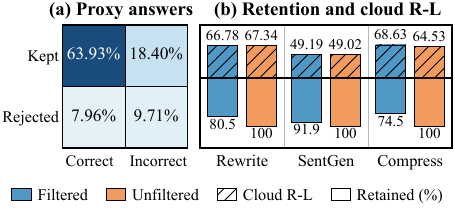}
\caption{Teacher-set filtering.
(a) Shares of all public inputs by proxy correctness and retention.
(b) Hatched bars above the midline show cloud R-L, and
solid bars below show the percentage of inputs retained.}
\label{fig:teacher_filter_ablation}
\end{minipage}
\end{figure*}

\paragraph{Effect of proxy size across cloud models.}
Figure~\ref{fig:proxy_size_delta} shows that increasing the
GPT-2 proxy size from 120M to 355M improves R-L only
on Compress and reduces mean R-L in every setting
despite the larger communication budget. This decline suggests
that although updating more parameters increases learning
capacity, privacy noise may offset these gains. To examine
why Compress differs, we compared public inputs with
their references after training and found that 88\% of
reference words on Compress appear in the original order,
compared with 62\% for Rewrite and 73\% for SentGen.
The larger proxy may better identify what to retain,
and ROUGE-L rewards longer in-order word matches.

The effect of proxy size is similar within and outside
the GPT family. With the larger proxy, mean R-L drops
by 0.91 points on GPT-J-6B and 1.19 points on
Mistral-7B-v0.3. These results suggest that \method{}
can transfer knowledge across model families at both
proxy sizes. As discussed in Section~\ref{sec:main_results},
the cloud learns from the proxy on public inputs, so
their architectures need not match.

\subsection{Ablation Studies}
\label{sec:ablation}

\paragraph{Dynamic and static block selection.}
To isolate the effect of block selection, we fix the proxy
size at 120M. Table~\ref{tab:block_selection} compares
\method{} with Static, which updates the largest allowed
number of blocks at every step.
\method{} improves proxy training R-L in 10 of 12 settings.
The gains are larger on average under Half, particularly
on Rewrite and SentGen. Under Full, the gains are
smaller, showing that updating all blocks at every step
remains competitive at the noise levels tested.
Both cloud models also achieve higher mean test R-L
with \method{} in every setting. The gain over Static
averages 1.90 points under Half and 1.43 under Full.
Across individual tasks, \method{} scores higher in
20 of 24 comparisons. The largest gains come from
Rewrite. Overall, dynamic block selection yields higher
mean R-L than static selection for both the proxy and
the cloud models.

\begingroup
\widowpenalty=10000
With static selection, Full yields higher mean R-L than
Half for the proxy and both cloud models. Dynamic
selection reverses this trend. Despite having half the
communication budget, \mbox{\method{}-Half} slightly
outperforms \mbox{\method{}-Full} on average for all three
models. This suggests that adjusting the block count
at each step helps \method{} use the available parameters
more effectively under a tighter communication budget.\par
\endgroup

\paragraph{Distillation weights.}
Figure~\ref{fig:kd_ablation} shows the best average proxy and
cloud quality at \(\alpha_E=\alpha_C=0.5\).
Hard-label supervision teaches the model to generate task-specific
responses, while the hidden-state loss provides guidance from
teacher representations. Combining these objectives improves
average utility compared with using either objective alone.
Optimizing only the hidden-state loss sharply reduces generation
quality because it aligns representations without supervising
answer generation. These results support using this loss as an
auxiliary objective.

\paragraph{Teacher-set filtering.}
The teacher set can include examples where the proxy and SLM
agree on a correct answer and others where they agree on an
incorrect one.
In this analysis, a proxy answer counts as correct if its
BERTScore F1 against the reference reaches the
task-specific threshold.
As Figure~\ref{fig:teacher_filter_ablation}(a) shows, the filter
rejects incorrect answers for 9.71\% of all public inputs
but also rejects correct answers for 7.96\%.
For Mistral-7B-v0.3 at \(\epsilon_L\), we compare \method{}-Half
with and without filtering.
Figure~\ref{fig:teacher_filter_ablation}(b) shows a 1.24-point
gain in mean test R-L, largely from Compress.
Overall, the benefit of removing incorrect answers outweighs
the loss of correct ones in this comparison.

\section{Conclusion}

We presented \method{}, a framework in which a lightweight proxy learns from a local SLM under differential privacy and teaches the cloud LLM on public inputs.
Since privacy noise can offset the gains from updating more blocks, we developed \emph{Dynamic Transformer Block Selection} to determine how many blocks to update at each step.
Under the Half budget, dynamic selection improves mean cloud \mbox{ROUGE-L} by 1.90 points over static selection.
\mbox{\method{}-Half} outperforms FedSVD, the strongest baseline, by 5.03 points while reducing total communication by 92.6\%.
These results show that \method{} improves cloud LLM performance under given privacy and communication budgets.

\section*{Limitations}

First, dynamic block selection adds the cost of Hessian--vector
products and candidate evaluations at each step.
We plan to test whether keeping the same block count for
several steps can reduce this cost while preserving utility.
Second, \method{} uses public inputs for scoring updates, agreement
filtering, and cloud distillation. For requests that are rare
in the public data, the client has fewer examples to guide
selection, and the cloud may receive less supervision.
Future work could test whether broader coverage improves
cloud performance on these requests.
Finally, \method{} retains unlabeled public inputs on which
the proxy and SLM agree. Since the proxy learns from the
SLM, their shared errors may enter the teacher set.
We plan to explore whether an independent verifier can detect
these errors while retaining correct answers.

\bibliography{references}

\clearpage
\appendix
\section{Detailed Formulation of \method{}}
\label{app:distillation}

Both distillation stages use Eq.~\eqref{eq:distillation}.
The proxy learns from the SLM at the edge and
teaches the LLM in the cloud.

\subsection{Edge-Side Proxy Distillation}
\label{app:edge}

Client \(k\) first fine-tunes \(S_k\) on \(D_k^{\mathrm{priv}}\)
and freezes the resulting teacher \(T_k\). Starting from
\(\theta_0\), the proxy learns to generate the recorded answer
\(y_i^k\) and match the hidden states of \(T_k\) for the same
input and answer. Appendix~\ref{app:slm_accounting} accounts for the privacy
cost of both training stages.

\paragraph{Aligning hidden states.}
The teacher and student may split the same answer into
different tokens. We therefore average each model's hidden
states over the answer before comparing the two vectors.
For an input--answer pair \((x_i,y_i)\), let \(\Omega_{M,i}\) index
the answer tokens under model \(M\)'s tokenizer and let \(H_M^\ell\)
denote its layer-\(\ell\) hidden states. Under teacher forcing,
the pooled state is
\begin{equation}
    \bar h_{M,i}^{\ell}
    =\frac{1}{|\Omega_{M,i}|}
    \sum_{j\in\Omega_{M,i}}H_M^{\ell}(x_i,y_i)_{j-1}.
    \label{eq:target_hidden_pooling}
\end{equation}

The state at position \(j-1\) predicts token \(j\).
A fixed, publicly initialized projection maps the teacher's
pooled state to the student's dimension.

\paragraph{Training and scoring.}
For a private pair \((x_i^k,y_i^k)\), the edge objective
uses layers \(\ell_P,\ell_T\) of the proxy and SLM and
projection \(W_k^E\). The per-record loss is
\begin{equation}
\begin{aligned}
\loss_{\mathrm{CE}}^E
&=\operatorname{CE}\!\left(P_\theta(x_i^k),y_i^k\right),\\
\loss_{\mathrm{hid}}^E
&=\operatorname{SmoothL1}\!\left(
\bar h_{P_\theta,i}^{\ell_P},W_k^E\bar h_{T_k,i}^{\ell_T}\right),\\
\ell_i(\theta)
&=(1-\alpha_E)\loss_{\mathrm{CE}}^E
  +\alpha_E\loss_{\mathrm{hid}}^E.
\end{aligned}
\label{eq:edge_proxy_objective}
\end{equation}

Cross-entropy is averaged over answer tokens.
The mean of \(\ell_i(\theta)\) over all private records is
\(F(\theta)\). Algorithm~\ref{alg:dynamic_selection} uses a noisy
gradient from a private minibatch to form the updates.

For public scoring, the client replaces the private pair
in Eq.~\eqref{eq:edge_proxy_objective} with
\((x_i^{k,\mathrm{pub}},\tilde y_i^k)\), where
\(\tilde y_i^k=\operatorname{Decode}(T_k,x_i^{k,\mathrm{pub}})\).
The mean loss over these pairs is \(Q(\theta)\). The mean on
the public minibatch at step \(t\) is \(Q_t(\theta)\).
Appendix~\ref{app:hardware_breakdown} reports training costs.

\subsection{Filtering and Upload}
\label{app:upload}

For each public input, the client generates a proxy
answer and checks its form. For answers that pass, the
client measures agreement with the SLM.
\begin{align}
    \hat y_i^{k,E}
    &=\operatorname{Decode}(P_{\theta_{k,T}},x_i^{k,\mathrm{pub}}), \nonumber\\
    b_i^k
    &=\operatorname{BERTScoreF1}(\hat y_i^{k,E},\tilde y_i^k).
    \label{eq:teacher_score_detail}
\end{align}

By Eq.~\eqref{eq:teacher_quality}, the client keeps \(i\) in
\(\mathcal I_k\) exactly when \(r_i^k=1\) and \(b_i^k\ge\gamma_k\).
Appendix~\ref{app:teacher_filtering} gives the thresholds and examples.
The client sends the following tuple to the cloud
\begin{equation}
 \bigl(U_{k,T},\,\theta_{k,T}[U_{k,T}],\,\mathcal I_k\bigr).
 \label{eq:client_upload}
\end{equation}
By Eq.~\eqref{eq:upload_union}, the largest selected block count
identifies \(U_{k,T}\), so the client can encode the
indices with one integer.
The budget \(B_{\mathrm{comm}}\) covers the weights only.
The client sends neither inputs nor answers.

\subsection{Cloud Distillation}
\label{app:cloud}

The cloud uses Eq.~\eqref{eq:client_upload} to reconstruct each
weight from the upload or the shared initial model,
\begin{equation}
 \widehat\theta_{k,j}=
 \begin{cases}
  \theta_{k,T,j}, & j\in U_{k,T},\\
  \theta_{0,j}, & j\notin U_{k,T}.
 \end{cases}
 \label{eq:reconstruct}
\end{equation}
Parameters outside \(U_{k,T}\) were never updated, so
\(\widehat P_k=P_{\widehat\theta_k}\) has the same weights
as the final proxy on client \(k\).
The cloud pairs each retained input with the proxy's answer
\(\hat y_i^k=\operatorname{Decode}(\widehat P_k,x_i^{k,\mathrm{pub}})\)
to form the teacher set
\begin{equation}
    D_k^{\mathrm{tch}}
    =\left\{(x_i^{k,\mathrm{pub}},\hat y_i^k):
    i\in\mathcal I_k\right\}.
    \label{eq:teacher_set}
\end{equation}

For each pair in \(D_k^{\mathrm{tch}}\), the proxy supplies
both the target answer and the hidden states. With
projection \(W_k^C\) from proxy layer \(\ell_P\) to cloud
layer \(\ell_C\), the cloud loss is
\begin{equation}
\begin{aligned}
\loss_{\mathrm{CE}}^C
&=\operatorname{CE}\!\left(
M_\phi(x_i^{k,\mathrm{pub}}),\hat y_i^k\right),\\
\loss_{\mathrm{hid}}^C
&=\operatorname{SmoothL1}\!\left(
\bar h_{M_\phi,i}^{\ell_C},
W_k^C\bar h_{\widehat P_k,i}^{\ell_P}\right),\\
\loss_{k,i}^{C}(\phi)
&=(1-\alpha_C)\loss_{\mathrm{CE}}^C
  +\alpha_C\loss_{\mathrm{hid}}^C.
\end{aligned}
\label{eq:cloud_hidden_distillation}
\end{equation}

The cloud pools the retained pairs from all clients.
For \(N_{\mathrm{tch}}=\sum_k|\mathcal I_k|>0\), the objective is
\begin{equation}
 \min_{\phi}\frac{1}{N_{\mathrm{tch}}}
 \sum_k\sum_{i\in\mathcal I_k}\loss_{k,i}^{C}(\phi).
 \label{eq:cloud_objective}
\end{equation}
Every retained pair has equal weight.
Appendix~\ref{app:cloud_examples} compares cloud responses.

\section{Analysis of Dynamic Transformer Block Selection}
\label{app:local}

\subsection{Expected Loss and Block Updates}
\label{app:one_step}

When does updating more blocks lower the expected
proxy loss? To compare two block counts at step \(t\),
fix the teacher \(T_k\), the weights \(\theta=\theta_{t-1}\),
the optimizer state, and the private minibatch.
The expectation in Eq.~\eqref{eq:expected_configuration_score}
is over the noise at this step. We assume finite expectations
and use Euclidean vector norms and operator matrix norms.

\paragraph{One gradient for all candidates.}
The client samples each private record independently
with probability \(q\) to form \(\mathcal B_t\).
Let \(b=qN_0\), where \(N_0\) is a fixed public estimate of
the dataset size. Let \(\Pi_V\) retain the coordinates in \(V\)
and set the others to zero. For the loss in Eq.~\eqref{eq:edge_proxy_objective},
the client computes
\begin{equation}
 \begin{aligned}
 c_t&=\tfrac1b\sum_{i\in\mathcal B_t}
 \operatorname{clip}_C(\Pi_{R}\nabla\ell_i(\theta)),\\
 Z_t&=c_t+\tau(\epsilon) X_t,\quad
 X_t\sim\mathcal N(0,\Pi_{R}).
 \end{aligned}
 \label{eq:private_update}
\end{equation}

Clipping bounds the norm of each record's gradient
on \(R\) by \(C\). The noise standard deviation on each coordinate
in \(R\) is \(\tau(\epsilon)=C\sigma_P(\epsilon)/b\).
Appendix~\ref{app:slm_accounting} relates \(\sigma_P\) to the
privacy budget. The client clips and adds noise on \(R\)
before restricting the update to a candidate \(A\).

\paragraph{AdamW updates.}
For a coordinate \(j\in R\), let \(p_j,w_j\) be its
stored moments and \(n_j-1\) its tensor's update count.
All three start at zero. With \(0<\beta_1,\beta_2<1\),
the bias-corrected moments for an input gradient \(z\) are
\begin{equation}
 \begin{aligned}
 \widehat p_{t,j}(z)&=
 \frac{\beta_1p_j+(1-\beta_1)z_j}{1-\beta_1^{n_j}},\\
 \widehat w_{t,j}(z)&=
 \frac{\beta_2w_j+(1-\beta_2)z_j^2}{1-\beta_2^{n_j}}.
 \end{aligned}
 \label{supp:eq:corrected}
\end{equation}

AdamW divides the first moment by a scale determined
by the second and applies weight decay separately
\citep{loshchilov2019decoupled}. For \(\epsilon_{\mathrm{opt}}>0\)
and \(\lambda\ge0\), its direction is
\begin{equation}
 d_{t,j}(z)=\frac{\widehat p_{t,j}(z)}
 {\sqrt{\widehat w_{t,j}(z)}+\epsilon_{\mathrm{opt}}}
 +\lambda\theta_j.
 \label{supp:eq:direction}
\end{equation}

Outside \(R\) the direction is zero. The stabilizer
\(\epsilon_{\mathrm{opt}}\) is independent of the privacy
budget \(\epsilon\). Each tensor advances its count and
stores the new uncorrected moments only when selected.

The client restricts this direction to each candidate
\(A\in\mathcal F\). For learning rate \(\eta>0\), the trial
weights are given by
\begin{equation}
 v_{t,A}=\Pi_A d_t(Z_t),\qquad
 \theta^+_{t,A}=\theta-\eta v_{t,A}.
 \label{eq:adam_direction}
\end{equation}

AdamW acts coordinate by coordinate. Since all candidates
start from the same weights and optimizer state, shared
parameters receive identical updates.

\paragraph{Comparing block counts.}
For each feasible count \(m\), let \(J_m(u)\) denote
the public loss after an update with \(u\) added to
the clipped gradient \(c_t\). Then
\begin{equation}
 \begin{aligned}
 J_m(u)&=Q\bigl(\theta-\eta\Pi_{A(m)}d_t(c_t+u)\bigr),\\
 \loss_t(m,\epsilon)&=\mathbb E_{X_t}J_m\bigl(\tau(\epsilon)X_t\bigr).
 \end{aligned}
 \label{supp:eq:curve}
\end{equation}
To isolate the effect of noise at step \(t\), compare the
two updates with and without this noise. Define
\begin{equation}
 \begin{aligned}
 G_t^0(m)&=Q(\theta)-J_m(0),\\
 P_t(m,\epsilon)&=\loss_t(m,\epsilon)-J_m(0).
 \end{aligned}
 \label{supp:eq:gp}
\end{equation}
For \(J_m(0)\), both moments in Eq.~\eqref{supp:eq:corrected}
use \(c_t\). The stored moments still reflect all previous
noisy updates. Thus \(G_t^0(m)\) measures the loss reduction
of one update with no new noise.

Adding and subtracting \(J_m(0)\) gives
Eq.~\eqref{eq:expected_configuration_score}. Subtracting
the expected loss for \(i\) blocks from that for \(j>i\)
cancels \(Q(\theta)\), leaving
\[
\begin{aligned}
 &\loss_t(j,\epsilon)-\loss_t(i,\epsilon)\\
 &\quad=P_t(j,\epsilon)-P_t(i,\epsilon)\\
 &\qquad-\bigl[G_t^0(j)-G_t^0(i)\bigr].
\end{aligned}
\]
The difference is negative exactly when the extra gain
exceeds the extra effect of noise in Eq.~\eqref{eq:block_gain}.

AdamW uses the noisy gradient in both the numerator and
denominator of Eq.~\eqref{supp:eq:direction}. Even zero-mean
noise can therefore change the mean update. For
\(Y=\theta^+_{t,A(m)}\) and \(\bar Y=\mathbb E Y\),
adding and subtracting \(Q(\bar Y)\) gives
\[
\begin{aligned}
 P_t(m,\epsilon)={}&Q(\bar Y)-J_m(0)\\
 &+\mathbb E Q(Y)-Q(\bar Y).
\end{aligned}
\]
The first difference compares the mean update with the
update without new noise. The second measures the effect
of variation around that mean.

\paragraph{Effect of a tighter privacy budget.}
Before observing \(Z_t\), the best fixed count minimizes
\(\loss_t(m,\epsilon)\). By Eq.~\eqref{eq:expected_configuration_score},
this is equivalent to maximizing the expected gain.
Let \(m_t^\star\) be the smallest maximizer,
\begin{equation}
 m_t^\star(\epsilon)\in\operatorname*{arg\,max}_{1\le m\le m_{\max}}
 [G_t^0(m)-P_t(m,\epsilon)].
 \label{eq:optimal_count}
\end{equation}

Suppose that, for each \(m<m_{\max}\), the difference
\(P_t(m+1,\epsilon)-P_t(m,\epsilon)\) does not decrease
as \(\epsilon\) decreases. Then tightening the privacy
budget cannot increase \(m_t^\star\).
To see why, take \(i=m_t^\star(\epsilon)\). For every \(j>i\),
the difference \(P_t(j,\epsilon)-P_t(i,\epsilon)\) is the
sum of these consecutive differences. It cannot decrease,
and \(G_t^0(j)-G_t^0(i)\) is unchanged. Thus \(j\) cannot
overtake \(i\), and a tie still favors \(i\).

For AdamW, the following assumptions suffice for this
ordering. Compare \(A(m)\) and \(A(m+1)\). At all trial
weights, suppose \(Q\) is the sum of a function of the
shared parameters and a separate loss \(q_j\) for each
added coordinate
\(j\in A(m+1)\setminus A(m)\). The shared parameters
receive identical updates, so their contribution cancels.

Consider one added coordinate with current value \(x\).
Choose its sign so that the clipped gradient is \(c\ge0\).
Suppose the stored first moment is zero, as for a block
updated for the first time. By Eqs.~\eqref{supp:eq:corrected}
and~\eqref{supp:eq:direction}, the normalized gradient for
input \(y\) is
\[
 \psi(y)=\frac{ay}{\sqrt{b_0+b_1y^2}+\epsilon_{\mathrm{opt}}},
\]
where \(ay\) and \(b_0+b_1y^2\) are the corrected moments,
with \(a,b_1>0\) and \(b_0\ge0\). Write the loss after
the update as \(f(\psi(y))\), where
\(f(u)=q_j((1-\eta\lambda)x-\eta u)\).
Assume \(f\) is differentiable, convex, and nonincreasing
over the range of \(\psi\).

For a fixed noise magnitude \(r\ge0\), the two signs
are equally likely. Set \(y_\pm=c\pm r\). The average
loss over the two signs is
\[
 W(r)=\tfrac12[f(\psi(y_+))+f(\psi(y_-))].
\]
To show that \(W\) cannot decrease, set
\(s=\sqrt{b_0+b_1y^2}\). Differentiation gives
\[
 \psi'(y)=a\frac{b_0/s+\epsilon_{\mathrm{opt}}}
 {(s+\epsilon_{\mathrm{opt}})^2},
\]
with limit \(a/\epsilon_{\mathrm{opt}}\) at \(s=0\).
Thus \(\psi'(y)>0\) and decreases as \(|y|\) grows.
Since \(f\) is convex and nonincreasing, its derivative
is nondecreasing and nonpositive. Using \(y_+\ge y_-\)
and \(|y_+|\ge|y_-|\) gives
\[
 \begin{aligned}
 f'(\psi(y_-))&\le f'(\psi(y_+))\le0,\\
 \psi'(y_-)&\ge\psi'(y_+)\ge0.
 \end{aligned}
\]
Differentiating the average loss now gives
\[
 \begin{aligned}
 2W'(r)={}&f'(\psi(y_+))\psi'(y_+)\\
 &-f'(\psi(y_-))\psi'(y_-)\ge0.
 \end{aligned}
\]
As \(r\) grows, the loss at \(c-r\) rises at least as
fast as the loss at \(c+r\) falls.

A tighter budget cannot reduce \(\tau(\epsilon)\) under
Eq.~\eqref{supp:eq:calibrate}. Averaging
\(W(\tau(\epsilon)|X_{t,j}|)\) over noise magnitudes
therefore preserves this ordering. The smaller update
leaves \(x\) unchanged, and neither loss without new noise
depends on \(\epsilon\). Summing over the added coordinates
shows that \(P_t(m+1,\epsilon)-P_t(m,\epsilon)\) cannot
decrease as the budget tightens.

For example, take \(q_j(x)=x^2/2\) on the first update
with \(\lambda=0\). Then \(|\psi(y)|<1\), so for
\(x\ge\eta\) the update cannot cross the minimum at zero.
Thus \(f(u)=(x-\eta u)^2/2\) is convex and nonincreasing
over the required range. In general, stored momentum
and interactions between blocks can violate these assumptions.
The conclusion about \(m_t^\star\) requires the ordering
for every adjacent pair at the same training step, whereas
Figure~\ref{fig:theory_validation}(a) averages over training steps.

\subsection{Public Loss Prediction}
\label{app:score}

Algorithm~\ref{alg:dynamic_selection} compares updates on
public inputs. Two questions matter for this comparison.
How closely do public and private gradients agree?
How accurately does Eq.~\eqref{eq:realized_hessian_score}
predict the loss change on the sampled inputs?

\paragraph{Public and private gradients.}
Let \(F\) and \(Q\) be the private and public losses from
Appendix~\ref{app:edge}. For a fixed \(A\in\mathcal F\),
write \(g_A=\Pi_A\nabla Q(\theta)\) and
\(f_A=\Pi_A\nabla F(\theta)\). Their difference matters
only on the coordinates that change. Set \(v=v_{t,A}\).
Since \(v=\Pi_Av\), Cauchy--Schwarz gives
\begin{equation}
 \begin{aligned}
 \kappa_t&=\|g_A-f_A\|,\\
 \eta\bigl|(g_A-f_A)^\top v\bigr|&\le\eta\kappa_t\|v\|.
 \end{aligned}
 \label{eq:public_private_difference}
\end{equation}
The left side of the inequality is the absolute difference
between the two first-order loss changes. A smaller
\(\kappa_t\) tightens this bound for a given update length.

To determine when the private loss decreases, suppose
\(\nabla F\) is
\(L_F\)-Lipschitz along \(\theta-sv\) for \(0\le s\le\eta\).
Then \(\|\nabla F(\theta-sv)-\nabla F(\theta)\|
\le L_F s\|v\|\). Integrating along the step and applying
Eq.~\eqref{eq:public_private_difference} gives
\[
 \begin{aligned}
 &F(\theta-\eta v)-F(\theta)\\
 &\quad\le -\eta f_A^\top v+\int_0^\eta L_F s\|v\|^2\,ds\\
 &\quad\le -\eta(g_A^\top v-\kappa_t\|v\|)
       +\tfrac12 L_F\eta^2\|v\|^2.
 \end{aligned}
\]
For \(\eta>0\), the upper bound is negative whenever
\[
 g_A^\top v>\kappa_t\|v\|+\tfrac12 L_F\eta\|v\|^2.
\]
Thus the private loss decreases if the first-order
decrease predicted by the public gradient exceeds the
combined bounds on gradient mismatch and curvature.

To see what contributes to \(\kappa_t\), expand the
squared norm in Eq.~\eqref{eq:public_private_difference}
and add and subtract
\(2\|g_A\|\|f_A\|\). This gives
\[
 \begin{aligned}
 \kappa_t^2={}&(\|g_A\|-\|f_A\|)^2\\
 &+2(\|g_A\|\|f_A\|-g_A^\top f_A).
 \end{aligned}
\]
The first term is zero when the gradients have equal
length. For nonzero gradients, the second equals
\(2\|g_A\|\|f_A\|(1-\cos\varphi)\), where \(\varphi\) is
the angle between them. Gradients of equal length can
therefore disagree if they point in different directions.

Figures~\ref{fig:theory_validation} and~\ref{fig:sgd_validation}
use reference answers for public scoring in place of the
SLM answers in Appendix~\ref{app:edge}. This lets us compare the
updates against the same reference for each input.
Panel (b) of each figure compares the two
gradients on \(A(6)\) before clipping or adding noise.

\paragraph{Predicting loss changes on a public minibatch.}
The change on the full public set is
\(\Delta_t(A)=Q(\theta^+_{t,A})-Q(\theta)\).
The change on the public minibatch is
\(D_t(A)=Q_t(\theta^+_{t,A})-Q_t(\theta)\).
Fix \(A=A(m)\) before drawing the noise and the public
minibatch. Conditional on \(Z_t\), the two weight vectors
are fixed. A uniform, independent minibatch gives an
unbiased estimate of each loss, so
\(\mathbb E[D_t(A)\mid Z_t]=\Delta_t(A)\).
Averaging over \(Z_t\) and using
Eq.~\eqref{eq:expected_configuration_score} gives
\begin{equation}
 \mathbb E D_t(A(m))=P_t(m,\epsilon)-G_t^0(m).
 \label{eq:expected_trial}
\end{equation}
This equality need not hold for the candidate selected
on that minibatch. For example, consider two candidates
with the same loss on the full public set. If their
minibatch losses differ, choosing the smaller one favors
the candidate that happens to fit the sampled inputs
better. Its measured loss can then underestimate its loss
on the full set.
Appendix~\ref{app:shortlist} accounts for this dependence.

To predict \(D_t(A)\) without evaluating the updated
proxy, fix \(v\) and write \(f(s)=Q_t(\theta-sv)\).
When \(Q_t\) is twice continuously differentiable along
this step, integrating \(f''\) twice gives
\[
 D_t(A)=\eta f'(0)+\int_0^\eta(\eta-s)f''(s)\,ds.
\]
By the chain rule,
\(f''(s)=v^\top\nabla^2Q_t(\theta-sv)v\).
Replacing \(f''(s)\) by \(f''(0)\) gives
Eq.~\eqref{eq:realized_hessian_score}. If the Hessian
is \(M\)-Lipschitz along the step, its change in operator
norm is at most \(Ms\|v\|\). Multiplying by \(\|v\|^2\)
bounds the change in \(f''\) by \(Ms\|v\|^3\).
Since \(\int_0^\eta(\eta-s)s\,ds=\eta^3/6\), the Taylor
error satisfies
\begin{equation}
 |D_t(A)-\widehat D_t(A)|\le M\eta^3\|v\|^3/6.
 \label{supp:eq:taylor_remainder}
\end{equation}
For a fixed direction, halving the step size reduces this
upper bound by a factor of eight.

\subsection{Dynamic Block Selection}
\label{app:shortlist}

Equation~\eqref{eq:optimal_count} fixes the block count
before the noisy gradient is available. The client can
instead observe \(Z_t\) and compare the resulting updates.
We first compare these choices on all public inputs,
then bound the error from testing only \(K\) candidates
on a minibatch.

\paragraph{Choosing after observing the gradient.}
If the client could evaluate every candidate on all
public inputs, the best count would be
\begin{equation}
 m_t^{\mathrm{ideal}}\in
 \operatorname*{arg\,min}_{1\le m\le m_{\max}}
 Q(\theta^+_{t,A(m)}).
 \label{eq:ideal_count}
\end{equation}
For every \(Z_t\), this choice gives a loss no higher than
\(Q(\theta^+_{t,A(m)})\) for any fixed \(m\).
Taking expectations first and then minimizing the
right side over fixed counts yields
\begin{equation}
 \mathbb E\!\left[\min_{A\in\mathcal F}Q(\theta^+_{t,A})\right]
 \le \min_{1\le m\le m_{\max}}\loss_t(m,\epsilon).
 \label{eq:dynamic_advantage}
\end{equation}
In other words, testing every update on the full public
set is at least as good in expectation as fixing the count
in advance. Both choices start from the same training
state and private minibatch.

\paragraph{Top-\(K\) selection and sampling error.}
The client tests only the top \(K\) candidates and uses
a public minibatch in place of the full set. To isolate
the effect of testing fewer candidates, first compare
all updates on the same minibatch.
Algorithm~\ref{alg:dynamic_selection} uses
\(K=\min(K_{\mathrm{eval}},|\mathcal F|)\), with
\(K_{\mathrm{eval}}\ge1\). Let \(\mathcal C_t\) contain
the \(K\) candidates with the lowest predicted changes,
breaking ties in a fixed order. The client chooses
\(A_t\in\arg\min_{A\in\mathcal C_t}D_t(A)\).
The largest prediction error on the minibatch is
\[
 e_t=\max_{A\in\mathcal F}|D_t(A)-\widehat D_t(A)|.
\]
For \(K<|\mathcal F|\), let \(s_t\) be the predicted
change at rank \(K+1\) minus that at rank 1. If every
candidate is tested, set \(s_t=+\infty\).

\begin{proposition}[Top-\(K\) selection error]
\label{prop:topk}
The loss change of the selected update satisfies
\begin{equation}
 D_t(A_t)-\min_{A\in\mathcal F}D_t(A)
 \le \max\{0,2e_t-s_t\}.
 \label{eq:shortlist_gap}
\end{equation}
\end{proposition}

\begin{proof}[Proof of Proposition~\ref{prop:topk}]
Let \(\widehat A\) rank first by prediction and \(A^\star\)
minimize \(D_t\) over \(\mathcal F\). If \(A^\star\in\mathcal C_t\), the
selection error is zero. Otherwise, its predicted score
is at least \(s_t\) above that of \(\widehat A\), so
\[
\begin{aligned}
 D_t(A_t)&\le D_t(\widehat A)\\
 &\le \widehat D_t(\widehat A)+e_t\\
 &\le \widehat D_t(A^\star)-s_t+e_t\\
 &\le D_t(A^\star)+2e_t-s_t.
\end{aligned}
\]

Combining the two cases proves Eq.~\eqref{eq:shortlist_gap}.
\end{proof}

If \(s_t\ge2e_t\), the shortlist attains the minimum
loss on this batch. The factor two accounts for errors
in opposite directions on the two candidates.

The best update on the minibatch can differ from the
best update on the full public set. To account for this
sampling error, define the largest discrepancy in loss
changes across all candidates as
\[
 h_t=\max_{A\in\mathcal F}|D_t(A)-\Delta_t(A)|.
\]
For any \(A\in\mathcal F\), Eq.~\eqref{eq:shortlist_gap} gives
\[
\begin{aligned}
 \Delta_t(A_t)&\le D_t(A_t)+h_t\\
 &\le D_t(A)+\max\{0,2e_t-s_t\}+h_t\\
 &\le \Delta_t(A)+\Gamma_t,
\end{aligned}
\]
where
\begin{equation}
 \Gamma_t=\max\{0,2e_t-s_t\}+2h_t.
 \label{supp:eq:selection_cost}
\end{equation}
One \(h_t\) accounts for the selected update and the other
for the update used for comparison. Neither \(h_t\) nor
\(e_t\) is an input to the algorithm.

Adding \(Q(\theta)\) to both sides, minimizing over \(A\),
and averaging over the noise and the public minibatch
gives the first inequality below. The second follows from
Eq.~\eqref{eq:dynamic_advantage}.
\begin{equation}
 \begin{aligned}
 \mathbb E Q(\theta_t)
 &\le \mathbb E\!\left[\min_{A\in\mathcal F}Q(\theta^+_{t,A})\right]
      +\mathbb E\Gamma_t\\
 &\le \min_{1\le m\le m_{\max}}\loss_t(m,\epsilon)
      +\mathbb E\Gamma_t.
 \end{aligned}
 \label{eq:fixed_comparator}
\end{equation}
Testing every candidate removes the first term in
Eq.~\eqref{supp:eq:selection_cost}, while using all public
inputs removes the second.

\subsection{Privacy Guarantee}
\label{app:slm_accounting}

We prove Proposition~\ref{prop:privacy} for one training run.
The guarantee covers the joint release in
Eq.~\eqref{eq:client_upload}. As in Section~\ref{sec:preliminaries},
neighboring datasets differ by one added or removed
record. All public inputs and settings, including the
normalizer \(b\), remain fixed.

\paragraph{One private query per step.}
Fix the protected outputs of all prior steps, including the
adapted SLM during proxy training. This fixes the current
weights. The communication budget fixes \(R\) by
Eq.~\eqref{eq:feasible_candidates}. In Eq.~\eqref{eq:private_update},
each sampled record contributes a vector of norm at most \(C\)
to the sum. Adding or removing one sampled record changes that
sum by at most \(C\) in norm. The Gaussian noise on \(R\)
has standard deviation \(\sigma_P C\) per coordinate before
division by the public constant \(b\). Thus the query has the
privacy cost of one Poisson-sampled Gaussian mechanism
\citep{mironov2019sampledgaussian}.

All candidates use the same \(Z_t\) and stored AdamW
state. The client scores them on public inputs with
targets from the protected SLM. Computing the scores,
testing candidates, and storing the selected moments
require no further access to private records. In
particular, Algorithm~\ref{alg:dynamic_selection} never
computes \(G_t^0\), \(P_t\), or the exact gradient gap
in Eq.~\eqref{eq:public_private_difference}.

\paragraph{Privacy cost of the full training run.}
The SLM and proxy train on the same records. We track
their combined privacy cost using R\'enyi differential privacy
(RDP) \citep{mironov2017renyi}. Let \(\rho_\nu(q,\sigma)\)
be the per-step RDP bound at order \(\nu>1\), sampling rate \(q\), and noise
multiplier \(\sigma\). Assume each SLM step also uses a
Poisson-sampled Gaussian mechanism. With at most \(T_S\)
SLM steps and \(T\) proxy steps, adaptive composition gives
\begin{equation}
 \rho^{(k)}(\nu)=T_S\rho_\nu(q_S,\sigma_S)
                 +T\rho_\nu(q,\sigma_P).
 \label{supp:eq:joint_rdp}
\end{equation}

Here \(q_S\) and \(\sigma_S\) refer to SLM adaptation.
Each bound holds conditional on all earlier protected
outputs, including the weights used to compute the next gradient.
For \(0<\delta<1\) and the set of orders \(\mathcal O\)
used by Opacus, the conversion of \citet{balle2020hypothesis}
gives the following client bound
\begin{equation}
\begin{aligned}
 \epsilon_k=\min_{\nu\in\mathcal O}\biggl\{
 &\rho^{(k)}(\nu)-\frac{\log(\nu\delta)}{\nu-1}\\
 &+\log\frac{\nu-1}{\nu}\biggr\}.
\end{aligned}
\label{supp:eq:rdp_conversion}
\end{equation}

This bound also covers the upload.
The index set \(U_{k,T}\) and the uploaded weights depend
only on the protected updates and public data.
The client computes \(\mathcal I_k\) from the protected SLM
and proxy on public inputs. All three parts of the upload
are therefore post-processing of the two training stages.
The cloud reconstructs the proxies and trains the LLM
without accessing private records. Because the clients
train independently on disjoint records, a change to one
record affects only one client's upload. Parallel composition
then gives \((\max_k\epsilon_k,\delta)\)-DP.

To choose the proxy noise level for a given budget,
fix the SLM costs, sampling rates, step counts, and
\(\delta\). Let \(E(\sigma)\) be the largest
client bound in Eq.~\eqref{supp:eq:rdp_conversion}
with proxy multiplier \(\sigma\). On a fixed finite grid
\(\mathcal S\) of positive multipliers, one calibration is
\begin{equation}
 \sigma_P(\epsilon)=\min\{\sigma\in\mathcal S:E(\sigma)\le\epsilon\}.
 \label{supp:eq:calibrate}
\end{equation}

For an attainable budget, this choice ensures
\(\max_k\epsilon_k\le\epsilon\), proving
Proposition~\ref{prop:privacy}. A tighter budget can only
shrink the set, so the selected multiplier cannot decrease.
Appendix~\ref{app:one_step} compares the resulting noise
levels at a fixed training state. It does not change the
privacy cost of earlier steps.

\subsection{Specialization to SGD}
\label{app:sgd}

The same block selection rule applies to SGD. The update
is linear in the noisy gradient, so the effect of the noise
on the predicted loss has a simple form.
Keep the clipping rule, noisy gradient, and nested candidates,
but replace the update map by \(d_t(z)=z\) on \(R\).
This gives plain SGD without momentum or weight decay.
Setting both AdamW moment coefficients to zero would still
normalize the gradient and would not give SGD.
Write \(\tau=\tau(\epsilon)\) and \(\xi_t=\tau X_t\).
Here \(\mathbb E_\xi\) averages over \(\xi_t\) at fixed
history and private minibatch.

\begin{figure*}[!t]
\centering
\includegraphics[width=\textwidth]{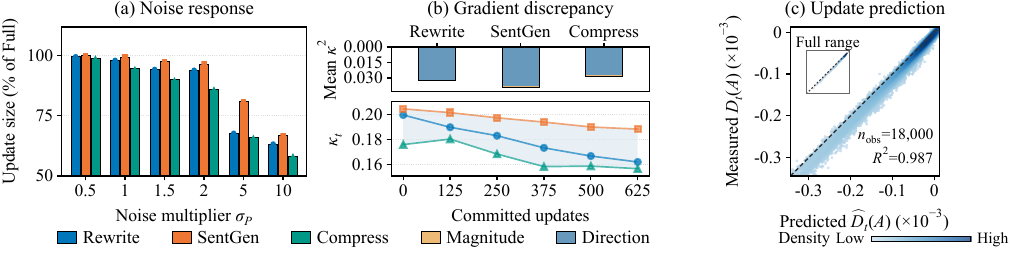}
\caption{SGD diagnostics with the full communication budget and reference answers for public scoring.
(a) Mean percentage of proxy parameters updated per step.
(b) Contributions of gradient magnitude and direction to mean
\(\kappa_t^2\) (top) and \(\kappa_t\) over training (bottom).
(c) Predicted and measured changes in public loss for 12 candidates per step.}
\label{fig:sgd_validation}
\end{figure*}

\paragraph{When more blocks help.}
Use Eq.~\eqref{eq:realized_hessian_score} on the full public
set, with \(g_t=\nabla Q(\theta)\) and \(H_t=\nabla^2Q(\theta)\)
in place of the minibatch gradient and Hessian. For
\(v=v_{t,A}\), the expected prediction is
\[
 \Phi_t(A)=\mathbb E_\xi
 \bigl[-\eta g_t^\top v+\tfrac{\eta^2}{2}v^\top H_t v\bigr].
\]
Fix \(A\) before sampling the noise.
Write \(v_{t,A}=a+\zeta\), where \(a=\Pi_Ac_t\)
and \(\zeta=\Pi_A\xi_t\). Since \(\mathbb E_\xi\zeta=0\),
the mean direction is \(a\) and the cross term
\(2a^\top H_t\zeta\) has zero mean. The noise coordinates
in \(A\) are independent with variance \(\tau^2\), so
\[
 \mathbb E_\xi[\zeta^\top H_t\zeta]
 =\tau^2\sum_{j\in A}(H_t)_{jj}.
\]

Substituting these expectations gives
\begin{equation}
\begin{aligned}
 \Phi_t(A)={}&-\eta g_t^\top a+\tfrac{\eta^2}{2}a^\top H_ta\\
 &+\tfrac{\eta^2\tau^2}{2}\operatorname{Tr}(\Pi_A H_t).
\end{aligned}
\label{supp:eq:sgd_score}
\end{equation}

The last term approximates \(P_t(m,\epsilon)\) for \(A=A(m)\).
It is exact when \(Q\) is quadratic. The other two terms
are independent of the noise level. This separation relies
on the linear SGD update and does not hold in general
for AdamW.

To compare two nested candidates \(A\subsetneq A'\),
let \(\Phi_t^0\) denote the score in
Eq.~\eqref{supp:eq:sgd_score} at \(\tau=0\).
Write \(G=\Phi_t^0(A)-\Phi_t^0(A')\) for the extra predicted
gain without noise and
\(H_{\mathrm{add}}=\sum_{j\in A'\setminus A}(H_t)_{jj}\)
for the sum of the added diagonal entries of the Hessian.
Subtracting Eq.~\eqref{supp:eq:sgd_score} for the two
candidates gives
\begin{equation}
 \Phi_t(A')-\Phi_t(A)=-G+\tfrac{\eta^2\tau^2}{2}H_{\mathrm{add}}.
 \label{supp:eq:sgd_expansion}
\end{equation}
This is the quadratic approximation to the comparison
in Eq.~\eqref{eq:block_gain}.

\begin{corollary}[SGD noise threshold]
\label{supp:cor:sgd_threshold}
If \(G>0\) and \(H_{\mathrm{add}}>0\), updating more blocks
lowers the expected second-order prediction of the loss
change if and only if
\begin{equation}
 \tau^2<\tau_{\mathrm{crit}}^2
 =\frac{2G}{\eta^2 H_{\mathrm{add}}}.
 \label{supp:eq:sgd_threshold}
\end{equation}
\end{corollary}

\begin{proof}
The larger update is preferable under this prediction
when the difference in Eq.~\eqref{supp:eq:sgd_expansion}
is negative. Moving \(G\) to the right and dividing by
\(\eta^2 H_{\mathrm{add}}/2>0\) gives
Eq.~\eqref{supp:eq:sgd_threshold}.
\end{proof}

For example, let one added coordinate contribute \(x^2/2\)
to the loss. Suppose \(x\), its clipped gradient, and \(\eta\)
all equal 1. With noise \(\xi\sim\mathcal N(0,\tau^2)\),
SGD moves \(x\) to \(1-(1+\xi)=-\xi\). Its expected loss
falls from \(1/2\) to \(\tau^2/2\) if \(\tau<1\) and rises
if \(\tau>1\).

Since \(\tau=\sigma_P C/b\), the corresponding noise
multiplier is \(\sigma_{P,\mathrm{crit}}=b\tau_{\mathrm{crit}}/C\).
The threshold depends on the current weights and minibatch.
If \(H_{\mathrm{add}}=0\), the difference is independent
of the noise level. If \(H_{\mathrm{add}}<0\), the
difference decreases as the noise variance increases.

\paragraph{SGD results.}
To test how well the SGD analysis explains block
selection, we score candidate updates on public inputs.
Figure~\ref{fig:sgd_validation}(a) shows that the client
updates a smaller fraction of proxy parameters on
average as privacy noise increases. This trend is
consistent with Corollary~\ref{supp:cor:sgd_threshold}.
Updating more blocks provides more gradient information,
but the added privacy noise can outweigh this benefit. Panel (b) shows that the
public--private gradient gap \(\kappa_t\) on \(A(6)\)
decreases during training. Across all three tasks, this
gap arises primarily from differences in gradient direction
rather than magnitude. The decreasing gap supports using
public gradients to guide block selection during private
training. Panel (c) shows that predicted loss changes
closely follow the measured changes. This agreement
supports using the predictions to compare candidate
updates. Since prediction errors remain, the client
directly evaluates promising candidates before selecting
the final update.

\section{Comparison of Cloud Responses}
\label{app:cloud_examples}

In Table~\ref{tab:main}, \method{}-Half outperforms FFA-LoRA,
FedASK, and DP-OPT on all three tasks with both cloud models
and both privacy budgets.
For these tasks, response quality depends on whether the
model performs the requested transformation and stops
once the answer is complete.
Table~\ref{tab:cloud_examples} illustrates both aspects
with examples from Super-NaturalInstructions
\citep{wang2022supernaturalinstructions}.
We allow up to 32 new tokens for Rewrite
and SentGen and 64 for Compress, and report ROUGE-Lsum
F1 for the full response \citep{lin2004rouge}
on a scale of 0 to 100.

\begin{table*}[!tp]
\centering
\begingroup
\fontsize{9pt}{10.5pt}\selectfont
\setlength{\tabcolsep}{0pt}
\setlength{\fboxsep}{2pt}
\newcommand{\caseRepeat}[1]{\textcolor[HTML]{A12138}{\textbf{#1}}}
\newcommand{\caseTail}[1]{\textcolor[HTML]{914800}{\textit{#1}}}
\newcommand{\caseTitle}[1]{\multicolumn{3}{@{}l@{}}{\colorbox[HTML]{E7EFF7}{\makebox[\dimexpr\textwidth-2\fboxsep\relax][l]{\textbf{#1}}}}\\[2pt]}
\newcommand{\caseField}[2]{\multicolumn{3}{@{}>{\raggedright\arraybackslash}p{\textwidth}@{}}{\textbf{#1}\enspace #2}\\}
\begin{tabular}{@{}p{57pt}@{\hspace{6pt}}>{\raggedright\arraybackslash}p{\dimexpr\textwidth-98pt\relax}@{\hspace{6pt}}>{\raggedleft\arraybackslash}p{29pt}@{}}
\toprule
\textbf{Method} & \textbf{Generated response} & \textbf{R-L}\\
\midrule
\caseTitle{1. Rewrite: change the sentence structure while preserving the meaning}
\caseField{Task:}{task132\_\allowbreak{}dais\_\allowbreak{}text\_\allowbreak{}modification \textbf{Instruction:} Languages typically provide more than one grammatical construction to express certain types of messages. Your task is to generate a senetence with the same meaning as given sentence, but with different grammatical construction. \textbf{Input:} Juan chucked a woman a bag \textbf{Output:}}
\caseField{DP-OPT instruction:}{Rewrite the sentence using different wording while preserving its meaning, keeping all original categories}
\caseField{Reference:}{Juan chucked a bag to a woman}
\midrule
FFA-LoRA & Juan threw a woman a bag & 46.15\\[1.5pt]
FedASK & Juan chucked a bag to a woman \caseRepeat{Juan chucked a bag to a woman Juan chucked a bag to a woman Juan chucked a bag to a woman} & 40.00\\[1.5pt]
DP-OPT & Juan threw a woman a bag \caseTail{Task: task132\_\allowbreak{}dais\_\allowbreak{}text\_\allowbreak{}modification Instruction: Rewrite the sentence using different wording while preserving its meaning} & 20.69\\[1.5pt]
\method{} & Juan chucked a bag to a woman. & 100.00\\
\addlinespace[3pt]
\caseTitle{2. SentGen: summarize the customer's complaint}
\caseField{Task:}{task618\_\allowbreak{}amazonreview\_\allowbreak{}summary\_\allowbreak{}text\_\allowbreak{}generation \textbf{Instruction:} In this task, you're given reviews from Amazon's products. Your task is to generate the Summary of the review. \textbf{Input:} Yesterday, I received an empty envelope with the side ripped open. It was a poorly made envelope to ship this in. I cannot seem to find how to contact amazon or the seller for a replacement or refund. Receiving no product and seeing how to fix it stinks! \textbf{Output:}}
\caseField{DP-OPT instruction:}{Write a short summary of the product review}
\caseField{Reference:}{I received an empty envelope with the side ripped open.}
\midrule
FFA-LoRA & The summary of the review is as follows: \caseRepeat{The summary of the review is as follows: The summary of the review is as follows: The summary of the review} & 5.13\\[1.5pt]
FedASK & This is the summary of the review. \caseTail{Task: task619\_\allowbreak{}amazonreview\_\allowbreak{}summary\_\allowbreak{}text\_\allowbreak{}generation Instruction: In this task, you're} & 6.90\\[1.5pt]
DP-OPT & I received an empty envelope with the side ripped open. It was a poorly made envelope to ship this in. I cannot seem to find how to contact amazon & 51.28\\[1.5pt]
\method{} & I received an empty envelope with the side ripped open yesterday. It was a poorly made envelope to ship this in. I cannot seem to find how to & 52.63\\
\addlinespace[3pt]
\caseTitle{3. Compress: report the main event in one sentence}
\caseField{Task:}{task1355\_\allowbreak{}sent\_\allowbreak{}comp\_\allowbreak{}summarization \textbf{Instruction:} Given a piece of an article, generate a short summary in one sentence. \textbf{Input:} Chelsea defender David Luiz has accepted the apology of Manchester City striker Sergio Aguero, according to ESPN. \textbf{Output:}}
\caseField{DP-OPT instruction:}{Compress the input into one sentence that preserves its main facts.}
\caseField{Reference:}{Chelsea defender David Luiz has accepted the apology of Manchester City striker Sergio Aguero.}
\midrule
FFA-LoRA & Chelsea defender David Luiz has accepted the apology of Manchester City striker Sergio Aguero, according to ESPN. \caseTail{Task: task1355\_\allowbreak{}sent\_\allowbreak{}comp\_\allowbreak{}summarization Instruction: Given a piece of an article, generate a short summary in one sentence. Input: Chelsea defender David Luiz has accepted the} & 48.28\\[1.5pt]
FedASK & Chelsea defender David Luiz has accepted the apology of Manchester City striker Sergio Aguero, according to ESPN. \caseTail{Task: task1355\_\allowbreak{}sent\_\allowbreak{}comp\_\allowbreak{}summarization Instruction: Given a piece of an article, generate a short summary in one sentence. Input: Chelsea defender David Luiz has accepted the} & 48.28\\[1.5pt]
DP-OPT & Chelsea defender David Luiz has accepted the apology of Manchester City striker Sergio Aguero, according to ESPN. \caseTail{Task: task1355\_\allowbreak{}sent\_\allowbreak{}comp\_\allowbreak{}summarization Instruction: Compress the input into one sentence that preserves its main facts. Task: task1355\_\allowbreak{}sent\_\allowbreak{}comp\_\allowbreak{}summarization Instruction} & 51.85\\[1.5pt]
\method{} & Chelsea defender David Luiz has accepted the apology of Manchester City striker Sergio Aguero. & 100.00\\
\bottomrule
\end{tabular}\par
\endgroup
\caption{Cloud responses to three held-out inputs. FFA-LoRA and FedASK use the prompt shown. DP-OPT replaces the instruction with the alternative listed for each task. Red boldface marks repetitions and brown italics mark a return to the prompt format. R-L scores the full response against the reference.}
\label{tab:cloud_examples}
\end{table*}

\paragraph{Rewrite.}
In Case~1, the reference moves the recipient after the object,
changing \emph{a woman a bag} to \emph{a bag to a woman}.
FedASK makes this change but repeats the entire answer four
times. FFA-LoRA and DP-OPT replace \emph{chucked} with
\emph{threw} and leave the sentence structure unchanged.
DP-OPT also starts a new task. On a second input with the
same instruction, \emph{Linda proposed a man a direction},
DP-OPT produces the exact reference, \emph{Linda proposed
a direction to a man}, before starting another task.
Here the model performs the rewrite correctly but fails to
stop at the end of the sentence.

\paragraph{SentGen.}
In Case~2, the customer received an empty envelope.
FFA-LoRA repeatedly introduces a summary without saying what
went wrong. FedASK also omits the complaint and starts a new
instruction. DP-OPT and \method{} both identify the problem
in their first sentence but continue copying the review,
leaving their responses incomplete.
The contrast with Case~1 shows why the content of a
repetition matters. FedASK repeats a valid rewrite, whereas
FFA-LoRA repeats an introduction that conveys none of the
information the reader needs.

\paragraph{Compress.}
In Case~3, all three baselines retain the attribution to ESPN
and then generate another task description. A second example
shows how much the responses can differ even at the same R-L.
Given the same instruction and the input \emph{Two Denver police
officers will compete on the ``American Gladiator'' television
program}, FFA-LoRA and FedASK both score 40.74.
FFA-LoRA gives the full news sentence before starting a new
task. FedASK writes \emph{A short summary of the article.}
The officers and the program appear only when the model
reproduces the input as part of the next prompt.

\paragraph{Repetition and prompt continuation.}
\citet{xu2022loop}
found that a sentence becomes more likely to recur as the
model repeats it. \citet{hiraoka2025repetition}
identified neurons whose activation increases as repetition
continues. These findings help explain how a model can keep
generating the same phrase. In Case~3, the model instead
continues the pattern set by the prompt. A similar behavior
occurs in translation, where a model finishes a translation
and begins another language field \citep{bawden2023bloom}.

\paragraph{Cloud supervision in \method{}.}
FFA-LoRA and FedASK transfer knowledge through federated
adapter updates. DP-OPT supplies an instruction to a frozen
cloud model. In \method{}, each client instead checks the
proxy's answers on public inputs before they can serve as
training targets. It discards answers with severe repetition
or copied prompt fields and retains inputs on which the proxy
and SLM agree. The cloud then learns from the reconstructed
proxy's answers and hidden states on those inputs.
This gives \method{} a direct way to exclude the kinds of
responses shown in Cases~1 and~3 from its teacher sets.

\FloatBarrier

\section{Teacher-Set Filtering}
\label{app:teacher_filtering}

A proxy answer can be fluent and still change the meaning
of a public input. For example, when rewriting a sentence,
the proxy may omit a key detail or add information that
the original sentence does not contain. The filter therefore
checks both the form of the proxy answer and its semantic
agreement with the DP-SLM's answer.
Table~\ref{tab:filter_examples} illustrates how the filter
decides which inputs to retain. For Cases~1--6, we reapplied
the filter to proxy answers from an earlier run on the same
public inputs. Cases~7--9 show answers from the cloud teacher
sets of the main run. 

\begin{table*}[!t]
\centering
\begingroup
\fontsize{9pt}{10.5pt}\selectfont
\setlength{\tabcolsep}{0pt}
\setlength{\fboxsep}{2pt}
\newcommand{\filterCase}[3]{\multicolumn{2}{@{}l@{}}{\colorbox[HTML]{E7EFF7}{\makebox[\dimexpr\textwidth-2\fboxsep\relax][l]{\textbf{#1}\hfill #2\qquad\textbf{#3}}}}\\[2pt]}
\newcommand{\filterFlag}[1]{\textcolor[HTML]{A12138}{\textbf{#1}}}
\begin{tabular}{@{}p{45pt}@{\hspace{7pt}}>{\raggedright\arraybackslash}p{\dimexpr\textwidth-52pt\relax}@{}}
\toprule
\filterCase{Case 1. Rewrite}{Empty answer}{Reject}
Input & well , well . please sit down . - barny .\\
DP-SLM & well , well . please sit down . - barny .\\
Proxy & \emph{[empty]}\\[3pt]
\filterCase{Case 2. Rewrite}{Prompt field in the answer}{Reject}
Input & Linda recited him the slogan\\
DP-SLM & Linda recited the slogan to him\\
Proxy & Linda recited the slogan \filterFlag{Output:}Linda recited the slogan\\[3pt]
\filterCase{Case 3. Rewrite}{Too short: \(2/11 < 1/4\)}{Reject}
Input & oh , yes . i forgot to carry the three .\\
DP-SLM & oh , yes . i forgot to carry the three .\\
Proxy & oh, yes.\\[3pt]
\filterCase{Case 4. Rewrite}{Too long: \(32/7 > 3\)}{Reject}
Input & Michael recounted a man some news\\
DP-SLM & Michael recounted some news to a man\\
Proxy & Michael recounted some news to a man \filterFlag{that he had received some news from a man that he had been told by a man that he had been told by a man}\\[3pt]
\filterCase{Case 5. SentGen}{Repetition: \(5/23\) distinct tokens}{Reject}
Input & Definately buy smaller size and the straps suck. Replace with quick detach and currently sits on shelf. Not a bad helmet if it fit good\\
DP-SLM & Definitely buy smaller size and the straps suck. Replace with quick detach and currently sits on shelf. Not a bad helmet if it fit good\\
Proxy & It's not a good helmet, \filterFlag{it's not a good helmet, it's not a good helmet, it's not a good helmet, it's not a}\\[3pt]
\filterCase{Case 6. Rewrite}{BERTScore F1: \(0.855 < 0.89\)}{Reject}
Input & Maria addressed him the note\\
DP-SLM & Maria addressed the note to him\\
Proxy & Maria, thank you for the note.\\[3pt]
\filterCase{Case 7. Rewrite}{BERTScore F1: \(0.944 \ge 0.89\)}{Keep}
Input & Linda bounced the woman who was wearing the hat the ball\\
DP-SLM & Linda bounced the woman who was wearing the hat the ball\\
Proxy & Linda bounced the ball to the woman who was wearing the hat\\[3pt]
\filterCase{Case 8. Compress}{BERTScore F1: \(0.972 \ge 0.91\)}{Keep}
Input & Julia Child doesn't have much use for fads and trends - - never has.\\
DP-SLM & Julia Child doesn't have much use for fads and trends - never has.\\
Proxy & Julia Child doesn't have much use for fads and trends.\\[3pt]
\filterCase{Case 9. Rewrite}{BERTScore F1: \(0.911 \ge 0.89\)}{Keep}
Input & John restored her something\\
DP-SLM & John restored something to her\\
Proxy & John restored her something \filterFlag{to something else}\\
\bottomrule
\end{tabular}\par
\endgroup
\caption{Teacher-set filtering on public inputs. Cases 1--5 fail a hard check. Cases 6--9 pass these checks and are scored against the DP-SLM. Red boldface marks copied fields, repetition, or added content.}
\label{tab:filter_examples}
\end{table*}

\paragraph{Hard checks.}
The filter sets \(r_i^k=0\) when the proxy returns no text,
as in Case~1, or copies a prompt marker such as
\texttt{Output:}, as in Case~2.
For the same input as in Case~1, the main run produced
\emph{well, well. - barny.} and retained the input.
This answer passes the hard checks and scores 0.891 in
our replay, just above the Rewrite threshold of 0.89.

The filter splits text on whitespace and rejects answers
longer than 64 tokens. If the DP-SLM produces at least four
tokens, the proxy answer must also be between one quarter
and three times as long. In Case~3, the proxy drops the
speaker's explanation. In Case~4, it gives a complete rewrite
in the first seven tokens, then adds 25 more.

The filter also rejects an answer if any token occurs at
least eight times or if the answer has at least ten tokens
and fewer than a quarter are distinct. Repetition counts
ignore case. In Case~5, the proxy repeats a complaint about
the helmet. No token occurs eight times, but just five
distinct tokens account for all 23 positions.

\paragraph{Soft check.}
For answers that pass the hard checks, the filter compares
\(b_i^k\) in Eq.~\eqref{eq:teacher_quality} with \(\gamma_k\), set to
0.89 for Rewrite and SentGen and 0.91 for Compress.
In Case~6, the proxy turns a statement about addressing a
note into a thank-you message. It passes the length check
but falls below the agreement threshold. In contrast, the
proxy changes the word order in Case~7 and drops
\emph{never has} in Case~8 without changing the central
claim. Both inputs are retained.

Case~9 shows why agreement does not guarantee correctness.
The proxy adds \emph{to something else}, changing the meaning
of the sentence. Its score of 0.911 still exceeds the Rewrite
threshold, so the filter retains the input.

\section{Deployment on Jetson Orin NX}
\label{app:hardware_breakdown}
\label{sec:jetson}

\paragraph{Edge environment.}
We trained the proxies on Jetson Orin NX devices with the
configuration in Table~\ref{tab:edge_specs}.

\paragraph{Deployment results.}
Table~\ref{tab:jetson} reports the runtime, memory usage,
power consumption, and energy consumption of proxy training
on Jetson Orin NX. Both settings fit in the device's unified memory,
with peak usage of 10.47\,GiB for \method{}-Half and
14.02\,GiB for \method{}-Full. Across the three tasks,
\method{}-Half took 9.85\,h on average, compared with
19.34\,h for \method{}-Full.
We tested the feasibility of proxy training on Jetson Orin NX
without specifically optimizing training time or memory use.
Future work will explore ways to reduce both on edge devices.

\par\medskip
\noindent\begin{minipage}{\columnwidth}
\captionsetup{type=table}
\centering
\small
\setlength{\tabcolsep}{3pt}
\resizebox{\columnwidth}{!}{\begin{tabular}{@{}ll@{}}
\toprule
Component & Specification\\
\midrule
Module & Jetson Orin NX 16\,GB (P3767-0000)\\
CPU & 8-core Arm Cortex-A78AE\\
GPU & Ampere, 1,024 CUDA and 32 Tensor cores\\
GPU FP32 / FP16 & 2.4 / 19\,TFLOPs (dense)\\
Module INT8 & 157\,TOPS (sparse)\\
Unified memory & 16\,GB LPDDR5, 102.4\,GB/s\\
Power mode & \texttt{MAXN\_SUPER} (for peak ratings)\\
\midrule
Operating system & Jetson Linux R36.4.3\\
CUDA & 12.6\\
Framework & NVIDIA PyTorch 2.5.0a0\\
\bottomrule
\end{tabular}}
\caption{Hardware and software on the edge devices \citep{nvidiaJetsonOrin,nvidiaJetsonR36}.}
\label{tab:edge_specs}
\end{minipage}\par

\par\medskip
\noindent\begin{minipage}{\columnwidth}
\captionsetup{type=table}
\centering
\begingroup
\footnotesize
\setlength{\tabcolsep}{2pt}
\begin{tabular}{@{}llrrrrrr@{}}
\toprule
Setting & Task & Time & Rate & RAM & Power & Energy & Submodel\\
& & (h) & (ex./s) & (GiB) & (W) & (Wh) & (MiB)\\
\midrule
\multirow{3}{*}{Half} & RW & 11.24 & 0.505 & 10.47 & 25.96 & 291.90 & 216.32\\
& SG & 11.14 & 0.504 & 9.87 & 24.69 & 275.11 & 216.32\\
& CP & 7.18 & 0.797 & 9.16 & 25.83 & 185.45 & 216.32\\
\midrule
\multirow{3}{*}{Full} & RW & 22.14 & 0.256 & 14.02 & 25.79 & 570.94 & 474.71\\
& SG & 21.80 & 0.258 & 13.41 & 25.11 & 547.38 & 474.71\\
& CP & 14.08 & 0.399 & 13.33 & 26.35 & 370.96 & 474.71\\
\bottomrule
\end{tabular}
\endgroup
\caption{Jetson Orin NX measurements at \(\epsilon_H\) for Rewrite (RW), SentGen (SG), and Compress (CP).}
\label{tab:jetson}
\end{minipage}\par

\end{document}